\documentclass[%
reprint,
longbibliography,
amsmath,amssymb,
aps,
prb,
floatfix,
]{revtex4-2}
\usepackage[T1]{fontenc}
\usepackage{graphicx}%
\usepackage{xcolor}
\usepackage{dcolumn}%
\usepackage{bm}
\usepackage[
colorlinks,
linkcolor=teal,
citecolor=teal,
urlcolor=teal
]{hyperref}%
\usepackage[
subrefformat=parens,
labelformat=parens,
caption=false
]{subfig}
\usepackage{booktabs}
\usepackage{comment}

\usepackage{mlmodern}

\begin{document}

\title{%
Heat exchange and charge noise in an anyonic nonequilibrium steady state}
\author{Navketan Batra}
\affiliation{Department of Physics, University of Z{\"u}rich, 8057 Z{\"u}rich, Switzerland}

\date{\today}

\begin{abstract}
    Fractional quantum Hall edges provide a setting for studying transport far from equilibrium in interacting one-dimensional systems. Under thermal bias, the modes that carry current can receive fluctuations from several reservoirs and need not follow Gibbs distribution at a single temperature. We study the nonequilibrium steady state formed when two adjacent channels on a particle-like Jain edge are supplied at different temperatures and coupled by quasiparticle tunneling. In this geometry, refermionization gives exact scattering relations, but the incoming fermions are correlated. We calculate their two- and four-point functions using the bosonic description of the edge, and obtain the heat current and delta-T noise at arbitrary tunneling strength. The heat current retains the Landauer form, whereas the noise depends on which channel is heated. This asymmetry probes the connected four-point correlations of the incoming fermions and is absent for independent fermions with the same occupations. With two constrictions, our setup forms an optical-like Mach-Zehnder interferometer, and both observables depend on the anyon braiding phase. We also derive an exact relation for the zero-frequency charge noise under simultaneous voltage and temperature biases that describes the crossover to fractional shot noise.
\end{abstract}

\maketitle

\section{Introduction}\label{sec:intro}

Topological phases of matter in two dimensions support excitations carrying fractional charge and statistics~\cite{leinaas1977theory,wilczek1982quantum}, with fractional quantum Hall (FQH) liquids serving as the most established setting in which to observe these properties \cite{tsui1982two,Laughlin-arg,Halperin1984,Arovas1984fractional}. 
On a Hall plateau, low-energy transport is dominated by chiral edge channels. For a Laughlin state, the edge is described by a chiral Luttinger liquid, a fractional counterpart of a free chiral Dirac mode at $\nu=1$~\cite{wen1990chiral,wen1992theory,WenBook}. Introducing a quantum point contact (QPC) brings two such channels close to one another, facilitating quasiparticles to tunnel between them~\cite{review-FH,kane1992transmission}. 
Early measurements of the resulting shot noise successfully revealed the fractional quasiparticle charge~\cite{saminadayar1997observation,de1997direct,reznikov1999observation,kane1994nonequilibrium}. Accessing the braiding statistics required a further step, since a measurement must retain information about the relative ordering of quasiparticle trajectories \cite{stern2008anyons}. This became possible through spatial interferometry \cite{chamon1997:PhysRevB.55.2331,law2006:PhysRevB.74.045319,nakamura2020direct,kundu2023:mach-zehnder,nakamura2023:fabry,werkmeister2025anyon,samuelson2026slow,henzinger2603controlled}, and temporal noise correlation measurements \cite{rosenow2016current,bartolomei2020fractional,col2,col3,lee2023partitioning,ruelle2025time}, now understood as interferometry in the time domain \cite{lee2019negative,lee2022non}.  

Evidently, the tunneling response reveals more than the quasiparticle charge and statistics. The bias dependence of tunneling at QPC also carries information about the quasiparticle correlations at the edge~\cite{chamon1994sharp,rosenow2002nonuniversal,grayson1998continuum,schiller2024scaling,sabo2017edge,halperin2020fractional}. For instance, at a common source temperature, the crossover from thermal noise to shot noise with increasing voltage has been used to extract quasiparticle scaling dimensions~\cite{veillon2024observation,snizhko2015scaling,schiller2022extracting}. A temperature difference between the reservoirs provides a complementary way to probe the same channels at zero voltage bias. On top of that, since both charged and neutral modes carry heat, thermal transport is sensitive to the edge structure~\cite{Jezoin,texp1,melcer2023direct,t1,t3,kitaev2006:anyons} and has provided evidence for non-Abelian topological order in FQH states~\cite{texp2,dutta2022isolated}. Moreover, at a constriction, the same temperature difference that drives heat can also produce excess charge noise even when the average electric tunneling current vanishes~\cite{noise-review,eriksson2021general,tesser2023charge}. Such delta-T noise has been measured in atomic contacts, tunnel junctions, and quantum Hall circuits~\cite{lumbroso2018electronic,sivre2019electronic,larocque2020shot}. In quantum Hall devices, this noise is read out in the drains~\cite{zhang2026exact}.

In FQH junctions, the dependence of the tunneling noise on the reservoir temperatures reflects the quasiparticle correlations in the incoming edge channels~\cite{rech2020negative,schiller2022extracting,zhang2022delta,acciai2025role}.
Under a thermally biased setup, Rebora et. al.~\cite{rebora2022delta} obtained the incoming fermion propagator by expressing the refermionized field in terms of the two edge bosons, each at the temperature of its own reservoir. We adapt this treatment to the geometry of Ref.~\cite{batra:2023-chiral}, where quasiparticles tunnel between two copropagating channels on the same fractional edge. Neither channel is itself a free fermion mode, but quasiparticle tunneling between them can be written as tunneling between two chiral Dirac fermions~\cite{batra:2023-chiral}. Since each refermionized field is constructed from both physical fractional channels, its incoming fluctuations are supplied by both reservoirs. A related question motivated Ref.~\cite{shapiro2017}, where two Majorana modes at different temperatures combine into a single Dirac channel.

\begin{figure}
\centering
\includegraphics[width=0.98\linewidth]{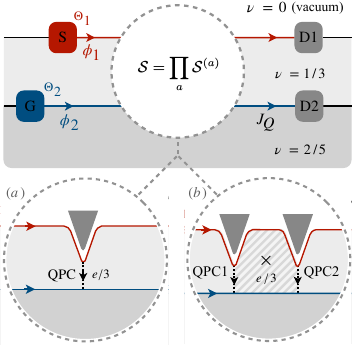}
\caption{Setup for heat transport and charge noise between two copropagating fractional quantum Hall edge channels. The channels $\phi_1$ and $\phi_2$ originate from reservoirs $S$ and $G$ that are maintained at temperatures $\Theta_1$ and $\Theta_2$ respectively, and propagate into separate drains ${\rm D}1$ and ${\rm D}2$. For bulk filling $\nu_b=2/5$, the channels are separated by an incompressible strip at $\nu=1/3$. 
The contact region can contain (a) a single constriction or (b) two constrictions forming an optical-like Mach-Zehnder interferometer. Dashed arrows indicate tunneling of charge $e^*=e/3$ quasiparticles across the $\nu=1/3$ incompressible strip. In (b), the shaded region forms the interference cavity, and $\times$ denotes a localized quasiparticle contributing to the interference phase. The scattering matrix $\mathcal{S}$ acts on the refermionized modes $\psi_i$. For two constrictions with equal propagation times, $\mathcal{S}=\mathcal{S}^{(2)}\mathcal{S}^{(1)}$. The heat transferred from channel 1 to channel 2 is denoted by $J_Q$.}
\label{fig:setup}
\end{figure}

In this work, we ask what state the refermionized fields inherit from two reservoirs at different temperatures and how their correlations enter the tunneling heat current between the channels and the delta-T noise measured downstream. For concreteness, we consider two adjacent copropagating channels on a $\nu_{\rm b}=2/5$ edge, as shown in Fig.~\ref{fig:setup}. At a constriction (QPC), quasiparticles of charge $e^{*}=e/3$ tunnel across the intervening incompressible FQH strip at $\nu=1/3$. The two channels have different conductances and reach the constriction in thermal states set by their respective reservoirs at temperatures $\Theta_1$ and $\Theta_2$. Moreover, our construction extends to any adjacent channel pairs on particle-like (generalized) Jain edges at $\nu_{\rm b}=n/(2np_{\Phi}+1)$, where tunneling across an incompressible strip at filling $k/(2kp_{\Phi}+1)$ transfers charge $e^{*}=e/(2kp_{\Phi}+1)$, with $1\leq k<n$ and $p_{\Phi}\in \mathbb{Z}^+$.

For these channel pairs, the leading quasiparticle tunneling operator has scaling dimension $\Delta = 1$ and can be written as a fermion bilinear~\cite{batra:2023-chiral}. At a single constriction [Fig.~\ref{fig:setup}(a)], this gives an exact scattering description. Most notably, varying the contact strength changes the tunneling probability while the charge $e^{*}$ transferred by the tunneling operator remains the same.  We also consider two constrictions, which forms the optical-like Mach-Zehnder interferometer~\cite{deviatov:2008,deviatov:2009,ponomarenko2010braiding,deviatov:2012,batra2025anyonic} shown in Fig.~\ref{fig:setup}(b). When the propagation time between the two constrictions is the same along both channels, the same scattering description applies~\cite{batra:2023-chiral}. Unlike in a conventional Mach-Zehnder device~\cite{MZ-heiblum,law2006:PhysRevB.74.045319,feldman2007:shot_noise}, tunneling between the channels leaves the enclosed topological charge unchanged. Moreover, electrostatic displacements of the two paths in the same direction also reduce charging effects that plague the Fabry-P{\'e}rot interfometer~\cite{rosenow2007influence,halperin2011:PhysRevB.83.155440,manfra19}. These favorable properties make the geometry [Fig.~\ref{fig:setup}(b)] well suited for interference experiments. Indeed, anyonic interference has recently been observed in related devices built from copropagating interface modes~\cite{chiral2024-1,chiral2024-2}. 

In the optical-like Mach-Zehnder geometry, previous work obtained the electrical current and noise at arbitrary tunneling strength, but treated the heat current between channels at different temperatures only in the weak-tunneling limit~\cite{batra2025anyonic}. The distinction lies in the incoming state. At a common reservoir temperature, the incoming refermionized modes are independent.  Indeed, a voltage bias enters through the chemical potentials and only shifts the average densities of the physical modes. When the reservoir temperatures differ, the refermionized modes mix fluctuations from different thermal baths and, consequently, its occupation is generally no longer a Fermi function. Such generalized occupation functions also arise in Luttinger junctions coupled to reservoirs at different temperatures~\cite{mintchev2013luttinger,gutman2010bosonization}. For the inequivalent channels considered here, the incoming refermionized modes are also correlated. Their occupations alone therefore do not determine the delta-T noise even though the exact scattering relations remain valid. 

Notably, the incoming state is still Gaussian, albeit exclusively in the bosonic fields, which permits us to evaluate all the required fermionic correlations as bosonic vertex correlators using conformal field theory~\cite{difrancesco1997:conformal}. Maintaining the reservoirs at different temperatures establishes a nonequilibrium steady state downstream of the constrictions~\cite{hershfield1993reformulation,bernard2012energy,bernard2016conformal,mintchev2020anyon}. We use the incoming correlations, combined with the scattering relations, to obtain the average tunneling heat current and zero-frequency delta-T noise in this state. At zero-voltage bias, the physical heat current involves a four-fermion term, but interestingly, we show that its contributions cancel when we take the difference between the incoming and outgoing heat fluxes. The resulting tunneling heat current therefore takes the Landauer form. Consequently, the interchannel Wiedemann-Franz ratio obtained at weak tunneling in ref.~\cite{batra2025anyonic} thus holds at any non-zero tunneling conductance. By contrast, the delta-T noise depends on which channel is heated. At fixed mean temperature, its leading order change, with respect to the equilibrium noise, is linear in the temperature difference and reverses sign when the reservoirs are interchanged. This term reflects correlations in the incoming nonequilibrium steady state that are not captured by the occupations alone. Besides, we show that independent fermions with the same occupations would instead give the same noise for either direction of heating.

The rest of the article is organized as follows. In Sec.~\ref{sec:setup_conventions}, we introduce the chiral Luttinger liquid description of the two copropagating edge channels and the Hamiltonian for quasiparticle tunneling between them. In Sec.~\ref{sec:marginal_tunneling}, we express the tunneling operator as a fermion bilinear and derive the energy-independent scattering matrix for a single constriction and for two constrictions with equal propagation times. We then determine the correlations and occupation functions of the incoming refermionized modes at unequal reservoir temperatures in Sec.~\ref{sec:ness}. Sections~\ref{sec:thermalcurrent} and~\ref{sec:deltaT} give the average tunneling heat current between the channels and the zero-frequency charge noise under thermal bias, respectively. We extend these results to simultaneous voltage and thermal biases in Sec.~\ref{sec:master} and conclude in Sec.~\ref{sec:conclusions}. The appendices give further mathematical details of the calculations and discuss the assumptions of the edge model.

\section{Model and conventions}\label{sec:setup_conventions}

Consider the edge of a topological liquid with bulk filling $\nu_{\rm b}=n/(2np_{\Phi}+1)$ for $n\ge 2$ and $p_{\Phi}\in\mathbb{Z}^+$, that supports $n$ copropagating channels described by chiral Luttinger liquid theory~\cite{wen1992classification,WenBook}. For concreteness, we take $\nu_{\rm b}=2/5$, corresponding to $n=2$ and $p_{\Phi}=1$, and the channel arrangement shown in Fig.~\ref{fig:setup}. Regardless of this choice, our formalism extends directly to other adjacent channel pairs in the generalized Jain sequence $\nu_{\rm b}=n/(2np_{\Phi}+1)$, and is discussed in Appendix~\ref{app:setup_and_RG}. Henceforth, we work with $\nu_{\rm b}=2/5$.
For a smooth confining potential, the two edge channels are spatially separated by an incompressible FQH strip at filling $\nu=1/3$ \cite{beenakker1990edge,macdonald1990edge,chklovskii1992electrostatics}. The outer channel separates the vacuum from the $\nu=1/3$ incompressible region, and the inner channel separates $\nu=1/3$ from the $\nu =2/5$ bulk [see Fig.~\ref{fig:setup}], so that each compressible mode carries a conductance $\sigma_i=\nu_i\sigma_0$ set by the filling discontinuities, $\nu_1=1/3$ and $\nu_2=2/5-1/3=1/15$, where $\sigma_0=e^2/(2\pi\hbar)$ is the conductance quantum. Quasiparticles of charge $e^*=e/3$ tunnel across the intervening FQH strip when the channels approach each other at a constriction. 

A single constriction geometry is sufficient to study the heat transferred between the two channels and the accompanying charge fluctuations [Fig.~\ref{fig:setup}(a)]. For generality, we consider the setup with two constrictions shown in Fig.~\ref{fig:setup}(b), where the tunneling contributions at QPC1 and QPC2 interfere. This results in an optical-like Mach-Zehnder geometry. The two paths enclose a segment of the $\nu=1/3$ incompressible state, marked by the shaded region in Fig.~\ref{fig:setup}(b). For this case, we also assume equal propagation times along the two channels. If the travel times differ by $\delta t$, we expect corrections to be small for $|\delta t|\ll \hbar \left[ \max(k_B\Theta_1,k_B\Theta_2,e^*|V|)\right]^{-1}$, where $V$ is the voltage bias. We keep $\hbar$ and $k_B$ explicit throughout.

The two channels emanate from reservoirs S and G in Fig.~\ref{fig:setup}, maintained at temperatures $\Theta_1$ and $\Theta_2$ respectively. We initially take the reservoir chemical potentials to be equal and measure energies relative to this common value. A voltage bias is introduced later in Sec.~\ref{sec:master}. Immediately upstream of QPC1, we assume the two physical channels to be in independent thermal states at their respective reservoir temperatures. Their joint density matrix is,
\begin{align}\label{eq:init_densitymat}
    \rho_0 = \frac{1}{\mathcal{Z}}\exp\left( -\frac{H_1}{k_B \Theta_1} - \frac{H_2}{k_B\Theta_2} \right),
\end{align}
where $H_i$ is the free Hamiltonian of the $i$th channel, and the normalization $\mathcal{Z}$ is fixed by ${\rm Tr}~\rho_0 =1$. Since both channels propagate downstream, tunneling at the constrictions does not modify this upstream state.

\subsection{Chiral Luttinger liquid model}

In the bosonized language, we describe the chiral modes by two right-moving chiral bosons \cite{vondelft1998:bosonization}, $\phi_1$ and $\phi_2$, subjected to the integrated Kac-Moody algebra, 
\begin{align}\label{eq:phi_commutation}
\left[\phi_i(x),\phi_j(x')\right] = i\pi \delta_{ij}\text{sgn}(x-x').
\end{align}
The common sign reflects the chirality of the two modes. In this normalization, the linear charge density in the $i$th channel is $\varrho_i=e\sqrt{\nu_i}\partial_x\phi_i/2\pi$. The free Hamiltonian of the $i$th channel, with propagation velocity $u_i$, reads,
\begin{align}\label{eq:freeHam}
    H_i = \frac{u_i\hbar}{4\pi} \int dx \left( \partial_x \phi_i \right)^2, 
\end{align}
with $H_0=H_1+H_2$. \textcolor{black}{In $H_0$, we neglect the residual density-density coupling between the channels away from the constrictions, where it is screened by the gates~\cite{bocquillon2014electron}.}  For an infinitely long edge, the bosonic two-point function, evaluated in the initial state $\rho_0$, takes the form,
\begin{equation}\label{eq:phi_correlation}
    \langle \phi_i(\tau)\phi_j(0) \rangle = \delta_{ij} \ln \left[ \tau_c g_{\Theta_i}(\tau) \right],
\end{equation}
where the chiral coordinate $\tau=t-x/u_i$ of the mode under consideration, and $\tau_c$ is a short-time regulator. The thermal propagator follows from the conformal mapping to a cylinder with imaginary time period $\hbar/(k_B\Theta)$,
\begin{equation}\label{eq:func_g}
    g_{\Theta}(\tau) = \frac{\pi k_B \Theta/\hbar}{\sin\left[ \pi k_B \Theta (\tau_c+i\tau)/\hbar \right]}.
\end{equation}
In the zero temperature limit $\Theta\rightarrow 0$, the function $g_{\Theta}(\tau)\rightarrow (\tau_c + i\tau)^{-1}$. The regulator is retained in products of fields and is set to zero $\tau_c\rightarrow 0^+$ at the end of the calculations. 

\subsection{Tunneling at the constriction}

At a QPC, the two channels approach one another, allowing quasiparticles to tunnel across the intervening $\nu=1/3$ FQH strip. We retain the process that transfers the fundamental quasiparticle of charge $e^{*}=e/3$. Taking the first QPC as the origin on both channels, we write the tunneling operator as,
\begin{align}\label{eq:tunneling_op}
T(0)=\mathcal{F}^{}_1\mathcal{F}_2^{\dagger}:e^{i\phi_1(0)/\sqrt{3}}:~:e^{-i\sqrt{5/3}\phi_2(0)}:,
\end{align}
where the unitary operators $\mathcal{F}_i^{}$ are the Klein factors, and :~: denotes normal ordering. \textcolor{black}{Since the bosonic fields on different channels commute Eq.~(\ref{eq:phi_commutation}), their vertex operators alone do not specify the relative exchange phases of quasiparticles on different channels. The Klein factors $\mathcal{F}_i$ account for these phases~\cite{guyon2002klein}.} From the charge density definition $\varrho_i = e\sqrt{\nu_i}\partial_x\phi_i/2\pi$, it follows that the operator $T$ removes a charge $e^*$ from the outer channel $\phi_1$ and deposits it on the inner channel $\phi_2$. 

The two-point function of the tunneling operator follows from Eq.~(\ref{eq:phi_correlation}). We get,
\begin{align}\label{eq:TT_correlator}
    \langle T(t)T^{\dagger}(0) \rangle = \tau_c^2
    \left[g_{\Theta_1}(t) \right]^{\alpha} \left[ g_{\Theta_2}(t) \right]^{\beta},
\end{align}
where $\alpha=1/3$ and $\beta=5/3$. \textcolor{black}{The Klein factors enter this correlator in the order $\mathcal{F}_1^{}\mathcal{F}_2^{\dagger}\mathcal{F}_2^{}\mathcal{F}_1^{\dagger} = 1$, so no exchange phase is acquired.} Since $\alpha+\beta=2$, the tunneling operator has scaling dimension $\Delta=(\alpha+\beta)/2=1$.

More generally, for any two adjacent channel pairs in the Jain edge at bulk filling $\nu_{\rm b}=n/(2np_{\Phi}+1)$ separated by an FQH strip at filling $k/(2p_{\Phi}k+1)$, with $1\leq k < n$, the tunneling charge is $e^*=e/(2p_{\Phi}k+1)$ and the exponents $\alpha$ and $\beta$ still sum to $\alpha+\beta=2$ for every such pair [see Appendix~\ref{app:setup_and_RG} for more details]. Here $e^*$ is the smallest quasiparticle charge supported by the intervening FQH strip. A local process that transfers $m$ identical quasiparticles changes the exponent in each vertex operator in Eq.~(\ref{eq:tunneling_op}) by a factor of $m$, giving the scaling dimension $\Delta_m = m^2 (\alpha+\beta)/2=m^2$. Processes with $m\geq 2$ are thus irrelevant at low energies. We provide further details of the scaling analysis in Appendix~\ref{app:setup_and_RG}.

To represent the marginal tunneling operator in Eq.~(\ref{eq:tunneling_op}) as a fermion bilinear, we first rescale the coordinate along each channel. Let $x_i$ denote the coordinate along channel $i$, measured from the first QPC. We introduce $\tilde{x}_i = u x_i / u_i$ and define $\tilde{\phi}_i(\tilde{x}_i)=\phi_i(u_i\tilde{x}_i/u)$, where $u>0$ is an arbitrary common velocity. \textcolor{black}{Note that only the spatial coordinates are rescaled, so the compactification radius of each boson is unchanged~\cite{hansson2017review}. The rescaling preserves the algebra in Eq.~(\ref{eq:phi_commutation}) and brings both free Hamiltonians to the form of Eq.~(\ref{eq:freeHam}) with a common velocity $u$. The same rescaling was used for a single point contact in Refs.~\cite{rebora2022delta,batra:2023-chiral}.} A single QPC remains at the origin on both channels, so the fermion bilinear constructed below is local for arbitrary channel velocities $u_1$ and $u_2$. 

For the two constrictions shown in Fig.~\ref{fig:setup}(b), let $L_i$ be the distance between the QPCs along channel $i$. The second QPC then couples fields at $\tilde{x}_i=uL_i/u_i$. Indeed, under the equal propagation time condition these coordinates are equal, $L_1/u_1=L_2/u_2$. Under this assumption, we denote the common rescaled separation by $l$. In the weak tunneling limit, deviations away from this condition were considered in Ref.~\cite{batra2025anyonic}. More on deviations from this limit are discussed in Appendix~\ref{app:equalproptime}. Henceforth, we omit the tildes on the rescaled coordinates.

Introducing the tunneling amplitudes $\Gamma_a=|\Gamma_a|e^{i\delta_a}$, where $\delta_a$ denotes the non-universal phase. Without loss of generality, we absorb all phases into the second QPC. The full Hamiltonian is,
\begin{align}\label{eq:full_Ham}
    H = H_0 + \left[ |\Gamma_1| T(0) + e^{i\varphi}|\Gamma_2| T(l) + \text{H.c.}  \right].
\end{align}
Here $T(l)$ is the tunneling operator in Eq.~(\ref{eq:tunneling_op}), evaluated at a common rescaled coordinate $l$. \textcolor{black}{QPC2 lies downstream of QPC1. When the two tunneling operators are interchanged at equal time, the vertex operators contribute a phase factor of $e^{i\pi(\alpha+\beta)}=1$. The two tunneling terms therefore commute without the need for a contact-dependent Klein factor.} The relative phase between the two tunneling amplitudes is,
\begin{align}\label{eq:interference_phase}
\varphi &= 2\pi\frac{e^*}{e}\frac{\Phi_{}}{\Phi_0} +\varphi_{\rm stat}+(\delta_2-\delta_1),
\end{align}
where $\Phi$ is the flux through the interference cavity, $\Phi_0=h/e$ is the flux quantum, and $(\delta_2-\delta_1)$ is the net nonuniversal contribution. The statistical phase $\varphi_{\rm stat}$ is set by the enclosed topological charge, represented by $\times$ in Fig.~\ref{fig:setup}(b). For the $\nu=1/3$ strip considered here, adding one localized $e/3$ quasiparticle changes $\varphi_{\rm stat}$ by $\Delta\varphi_{\rm stat} = -4\pi/3 \mod 2\pi$~\cite{WenBook}. Setting $\Gamma_2=0$ gives the single-constriction Hamiltonian corresponding to Fig.~\ref{fig:setup}(a).

\section{Refermionization and scattering theory}\label{sec:marginal_tunneling}

Since the scaling dimension of the tunneling operator in Eq.~(\ref{eq:tunneling_op}) is $\Delta=1$, we represent it as a fermion bilinear by a change of basis. In the rescaled coordinates, the same change of basis preserves the diagonal form of the free Hamiltonian.

\subsection{Refermionization}
We introduce bosonic fields $\xi_i$ such that the exponent in the tunneling operator Eq.~(\ref{eq:tunneling_op}) takes the form  $\exp[i(\xi_1-\xi_2)]$. In $\xi_i$ field basis,
\begin{align}\label{eq:boson_rot}
    \begin{pmatrix}
        \xi_1\\ \xi_2 
    \end{pmatrix} = \begin{pmatrix}
        c & s \\ -s & c
    \end{pmatrix} \begin{pmatrix}
        \phi_1 \\ \phi_2
    \end{pmatrix}, ~~~~~\text{with}~~~~~ s^2+c^2=1,
\end{align}
with $c=(\sqrt{\alpha}+\sqrt{\beta})/2$ and $s=(\sqrt{\alpha}-\sqrt{\beta})/2$. For $\nu_b=2/5$, they reduce to $c=(1+\sqrt{5})/(2\sqrt{3})$ and $s=(1-\sqrt{5})/(2\sqrt{3})$. Since the two fields have the same velocity in the rescaled coordinates, the free Hamiltonian becomes,
\begin{align}\label{eq:freeHam_xi_bosons}
    H_0 = \frac{u\hbar}{4\pi} \int dx \left[ \left( \partial_x\xi_1 \right)^2 + \left( \partial_x\xi_2 \right)^2 \right].
\end{align}

We now define the fermionic fields through the bosonization identity~\cite{vondelft1998:bosonization},
\begin{align}\label{eq:refermion}
    \psi_i(x) \equiv \frac{\eta_i}{\sqrt{2\pi \ell_c}} :e^{i\xi_i(x)}:,
\end{align}
where $\ell_c=u\tau_c$ is the length corresponding to the short-time cutoff $\tau_c$ in the rescaled coordinates. \textcolor{black}{The Klein factors $\eta_i$ ensure that $\psi_1$ and $\psi_2$ anticommute. Note that the allowed zero modes of the rotated fields $\{\xi_i\}$ are fixed by the compactification of the physical fields $\{\phi_i\}$ and cannot in general be chosen independently~\cite{difrancesco1997:conformal}. The bilinear $\psi_2^{\dagger}\psi_1^{}$ represents the physical transfer of a quasiparticle from channel 1 to channel 2.} Point splitting procedure gives $:\psi_i^\dagger\psi_i:~=\partial_x\xi_i/(2\pi)$, and Eq.~(\ref{eq:freeHam}) takes the for of chiral Dirac Hamiltonian $H_0=-iu\hbar \sum_i\int dx ~:\psi_i^{\dagger}\partial_x\psi_i^{}:$ (see Appendix~\ref{app:pointsplitting} for more details). The charge density of the refermionized modes is given by $\rho_i=e:\psi_i^\dagger\psi_i:$. Note that the physical channel densities $\varrho_i=e\sqrt{\nu_i}\partial_x\phi_i/2\pi$ are instead determined by the physical fields $\phi_i$, and are related to $\rho_i=e\partial_x\xi_i/2\pi$ through Eq.~\eqref{eq:boson_rot}.

The tunneling term at $a$th constriction takes the form,
\begin{align}\label{eq:fermionic_tunneling}
\Gamma_a T(x_a)+\rm{H.c.} &\rightarrow |\tilde{\Gamma}_a| e^{i\vartheta_a} \psi_2^{\dagger}(x_a)\psi^{}_1(x_a)+\rm{H.c.}, 
\end{align}
where $\tilde{\Gamma}_a=2\pi\ell_c \Gamma_a$, and $\vartheta_a$ is the relative phase Eq.~(\ref{eq:interference_phase}) absorbed into the second constriction, $\vartheta_2=\varphi$ and $\vartheta_1=0$. The factor $2\pi\ell_c$ accounts for the normalization of the refermionized fields. When the propagation times differ, the second constriction couples fields at distinct rescaled coordinates and no longer has this local bilinear form. 

\subsection{Energy-independent scattering}

Both propagation [Eq.~(\ref{eq:freeHam_xi_bosons})] and tunneling [Eq.~(\ref{eq:fermionic_tunneling})] are quadratic in the refermionized fields, which determines the scattering dynamics. Each QPC acts as a beam splitter for the fermions. Solving the chiral equations of motion across the contact at $x_a$ gives $\Psi(x_a^+,t)=\mathcal{S}^{(a)}\Psi(x_a^-,t)$, where $\Psi=(\psi_1,\psi_2)^{\rm T}$ and $x_a^\pm$ denote points immediately downstream and upstream of the contact. The matrix $\mathcal{S}^{(a)}$ takes the form, 
\begin{align}
    \mathcal{S}^{(a)} = \begin{pmatrix}
        \cos \gamma_a & -ie^{-i\vartheta_a} \sin\gamma_a \\ 
        -ie^{i\vartheta_a} \sin\gamma_a & \cos\gamma_a
    \end{pmatrix}
\end{align}
where $\gamma_a$ is a monotonic function of $|\tilde \Gamma_a|/u\hbar$, and the phases $\vartheta_1=0$ and $\vartheta_2=\varphi$. For a contact smeared over an infinitesimal region one finds $\gamma_a=|\tilde \Gamma_a|/u\hbar$~\cite{batra:2023-chiral}. In general, the relation between a bare QPC amplitude $\tilde{\Gamma}_a$ and $\gamma_a$ depends on the regularization. Indeed, the scattering amplitudes themselves provide the physical contact parameters. Within the linear dispersion and local constriction model, $\mathcal{S}^{(a)}$ is energy independent. The contact thus defines a scale-invariant scattering condition, with no crossover energy generated by tunneling.

For two QPCs, propagation between the contacts contributes the same phase to both modes. Factoring out this common phase gives $\mathcal{S}=\mathcal{S}^{(2)}\mathcal{S}^{(1)}$. We define transmittance $\mathcal{T}$ that is the probability of remaining in the same fermionic mode, and reflectance $\mathcal{R}$ as the probability of converting to the other mode by $\mathcal T=|\mathcal{S}_{11}|^2=|\mathcal{S}_{22}|^2$ and $\mathcal{R}=|\mathcal{S}_{12}|^2=|\mathcal{S}_{21}|^2=1-\mathcal{T}$ respectively. The effective tunneling strength is therefore controlled by,
\begin{align}\label{eq:effective_R}
    \mathcal{R}(\varphi) = \mathcal{R}_1\mathcal{T}_2 + \mathcal{R}_2\mathcal{T}_1 + 2\cos\varphi \sqrt{\mathcal{R}_1\mathcal{R}_2\mathcal{T}_1\mathcal{T}_2},
\end{align}
where $\mathcal{R}_a=\sin^2\gamma_a$ and $\mathcal{T}_a = \cos^2\gamma_a$, with $\gamma_a \in [0,\pi/2]$. The same $\mathcal{R}$ determines the interchannel electrical conductance under voltage bias in Ref.~\cite{batra:2023-chiral}. Setting $\mathcal{R}_2=0$ gives the single-contact result. For two identical weak contacts, $\gamma_1=\gamma_2=\gamma\ll 1$, Eq.~(\ref{eq:effective_R}) gives $\mathcal{R}(\varphi)\simeq 2\gamma^2(1+\cos\varphi)$~\cite{batra2025anyonic}. 

Downstream of the constrictions, the outgoing fields $\psi_i^{\rm out}$ are related to the incoming fields $\psi_i$ by
\begin{align}\label{eq:s_mat}
    \psi_i^{\rm out}(x,t) = \sum_{j} \mathcal{S}_{ij} \psi_j(x,t).
\end{align}
Here $\psi_j(x,t)$ denotes the incoming field. The above relation determines how the refermionized fields $\psi_i$ scatter for any incoming state. The reservoir temperatures enter through the correlations of the incoming fields, which we evaluate next.

\section{Incoming nonequilibrium state}\label{sec:ness}

The scattering relations obtained above determine the outgoing operators in terms of the incoming fields. To compute the observables, their expectation values must be evaluated in the state prepared by the reservoirs. Although the Hamiltonian is quadratic in the refermionized mode, $\rho_0$ need not be Gaussian in these variables. To see this, we express the statistical weight in $\xi_i$ boson basis,
\begin{align}\label{eq:stat_weight_xi}
   \sum_{i} \frac{H_i}{k_B \Theta_i}  &= \frac{u\hbar}{4\pi} \left( \frac{c^2}{k_B \Theta_1} + \frac{s^2}{k_B \Theta_2} \right) \int dx (\partial_x \xi_1)^2 \nonumber \\
   & + \frac{u\hbar}{4\pi} \left( \frac{s^2}{k_B \Theta_1} + \frac{c^2}{k_B \Theta_2} \right) \int dx (\partial_x \xi_2)^2 \\
   & - \frac{u\hbar}{4\pi} 2cs \left( \frac{1}{k_B\Theta_1} - \frac{1}{k_B \Theta_2} \right) \int dx \partial_x \xi_1 \partial_x\xi_2. \nonumber
\end{align}
The first two terms are quadratic in the fermionic fields, while the mixed term is quartic since $\partial_x\xi_1\partial_x\xi_2\propto :\psi_1^\dagger\psi_1::\psi_2^\dagger\psi_2:$. Notably, its coefficient is proportional to $cs(\Theta_2^{-1}-\Theta_1^{-1})$, with $cs=(\alpha-\beta)/4$. Thus, in the basis that makes tunneling Hamiltonian quadratic, the incoming state is non-Gaussian when the reservoir temperatures differ.

Following Rebora et al.~\cite{rebora2022delta}, we evaluate the incoming fermion propagators in the basis of the physical edge channels $\{\phi_i\}$, which are independently thermal. Using Eq.~(\ref{eq:boson_rot}) and Eq.~(\ref{eq:phi_correlation}), we obtain,
\begin{subequations}\label{eq:twopoint_psi}
\begin{align}
\langle\psi_1^{\dagger}(\tau)\psi^{}_1(0)\rangle &=\frac{1}{2\pi u} [g_{\Theta_1}(\tau)]^{c^2} [g_{\Theta_2}(\tau)]^{s^2},\\
\langle\psi_2^{\dagger}(\tau)\psi^{}_2(0)\rangle &=\frac{1}{2\pi u} [g_{\Theta_1}(\tau)]^{s^2} [g_{\Theta_2}(\tau)]^{c^2}.
\end{align}
\end{subequations}
Here we used the independence of the incoming physical channels $\langle\phi_i\phi_j \rangle\sim \delta_{ij}$, and the averages are taken with respect to $\rho_0$. Each correlator contains fluctuations from both reservoirs $\Theta_1,\Theta_2$, with exponents fixed by the field rotation. At equal temperatures, the powers combine $c^2+s^2=1$, recovering the thermal free-fermion correlator. Since the incoming state conserves charge in each physical channel separately, $\langle\psi_2^{\dagger}\psi^{}_1\rangle=0$. However, this does not imply statistical independence. Indeed, their higher vertex correlations remain coupled at unequal temperatures.

To see this, consider the four-point correlator defined,
\begin{align}\label{eq:exchange_correlator}
E_+(\tau) & \equiv e^2\langle \psi_1^{\dagger}(\tau)\psi_2(\tau) \psi_2^{\dagger}(0)\psi_1(0)\rangle \nonumber\\
&=\frac{e^2}{(2\pi u)^2} [g_{\Theta_1}(\tau)]^{\alpha} [g_{\Theta_2}(\tau)]^{\beta}.
\end{align}
Up to normalization, this is the correlator $\sim \langle T^\dagger(\tau) T^{}(0)\rangle$. Additionally, the reverse exchange correlator $E_{-}(\tau)$, obtained by interchanging the fermion species, equals $E_+(\tau)$ at zero voltage bias.

It is instructive to compare this result with that of a hypothetical reference state of independent fermions having the same two-point functions as in Eq.~(\ref{eq:twopoint_psi}). In this reference state, Wick's theorem applies and gives $E_{\rm ref.}(\tau)=e^2\langle\psi_1^{\dagger}(\tau)\psi^{}_1(0)\rangle_{\rm ref.} \langle\psi^{}_2(\tau)\psi_2^{\dagger}(0)\rangle_{\rm ref.}$. Its ratio with Eq.~(\ref{eq:exchange_correlator}) is,
\begin{align}\label{eq:independence_ratio}
\frac{E_+(\tau)}{E_{\rm ref.}(\tau)} &=\left[\frac{g_{\Theta_1}(\tau)}{g_{\Theta_2}(\tau)}\right]^{(\alpha-\beta)/2}.
\end{align}
For unequal temperatures, this ratio generally differs from $1$. Since the two-point functions are the same in both states, the difference $E_+(\tau)-E_{\rm ref.}(\tau)$ gives the connected four-point contribution omitted by Wick factorization.

For a linear dispersion $\varepsilon= u \hbar q$, we define the occupation functions $n_i$ at a fixed upstream point by $n_i(\varepsilon) = u\int dt e^{-i\varepsilon t/\hbar}\langle\psi_i^{\dagger}(t)\psi_i^{}(0)\rangle$. Fourier transforming the products in Eq.~\eqref{eq:twopoint_psi} gives,
\begin{subequations}\label{eq:occupations}
\begin{align}
n_1(\varepsilon) &=\int_{-\infty}^{\infty}d\varepsilon' \mathcal{A}_{\Theta_1}^{c^2}(\varepsilon-\varepsilon') \mathcal{A}_{\Theta_2}^{s^2}(\varepsilon'), \\
n_2(\varepsilon) &=\int_{-\infty}^{\infty} d\varepsilon' \mathcal{A}_{\Theta_1}^{s^2}(\varepsilon-\varepsilon') \mathcal{A}_{\Theta_2}^{c^2}(\varepsilon'),
\end{align}
\end{subequations}
where, for $p>0$, the distribution $\mathcal{A}_{\Theta}^{p}(\varepsilon)$ is given by,
\begin{align}\label{eq:occupation_kernel_A}
\mathcal{A}_{\Theta}^p(\varepsilon) & \equiv \lim_{\tau_c\rightarrow 0^+} \frac{\hbar^{p-1}}{2\pi} \int_{-\infty}^{\infty}dt  ~e^{-i\varepsilon t/\hbar} [g_{\Theta}(t)]^p \\
&=\frac{(2\pi k_B \Theta)^{p-1}}{2\pi\Gamma(p)} e^{-\varepsilon/(2k_B\Theta)} \Big\vert \Gamma\left( \frac{p}{2} + \frac{i\varepsilon}{2\pi k_B\Theta}\right) \Big\vert^2. \nonumber
\end{align}
Here $\Gamma(\cdot)$ is the Gamma function, and the short-time regulator $\tau_c$ is taken to zero after the Fourier integral is evaluated. Related convolution representations of occupation functions have also been found in Ref.~\cite{mintchev2013luttinger}. For the case when $p=1$, $\mathcal{A}_{\Theta}^1(\varepsilon)$ is the Fermi function. At equilibrium, $\Theta_i=\Theta$, both occupations $n_i(\varepsilon)$ reduce to the Fermi distribution at $\Theta$. At unequal temperatures, neither occupation is generally a Fermi function. Notice that interchanging the reservoir temperatures simply interchanges $n_1$ and $n_2$ occupations. 

Next, we determine the incoming energy fluxes carried by the fermions. At zero voltage bias, heat and energy fluxes are the same. For each $\xi$ mode, the energy flux is,
\begin{align}\label{eq:incoming_energy_flux_psi}
J_{\psi_i} &\equiv\frac{u^2 \hbar}{4\pi} \left\langle :(\partial_x\xi_i)^2: \right\rangle.
\end{align}
Here, we normal order with respect to the zero-temperature vacuum, such that for an operator $\mathcal{O}$, the normal order of its product $:\mathcal{O}(x)^2:~=\lim_{y\rightarrow x}\mathcal{O}(x)\mathcal{O}(y)-\langle \mathcal{O}(x)\mathcal{O}(y) \rangle_{\rm vac.}$, where the vacuum expectation $\langle \cdot \rangle_{\rm vac.}$ is defined at zero temperature $\Theta_i\rightarrow 0$. Next, the point-split physical density correlator is,
\begin{align}\label{eq:P_def}
u^2\partial_x\partial_y \langle\phi_i(x)\phi_i(y)\rangle &=\frac{(\pi k_B\Theta_i/\hbar)^2}{\sin^2\left[\pi k_B\Theta_i\zeta/\hbar\right]} \equiv P_{\Theta_i}(\zeta),
\end{align}
where $\zeta=\tau_c-i(x-y)/u$. Normal ordering cancels the temperature-independent pole $1/\zeta^2$, after which the coincidence $y\rightarrow x$ limit is taken. This gives,
\begin{align}
\left\langle:(\partial_x\phi_i)^2:\right\rangle &=\frac{1}{3u^2} \left(\frac{\pi k_B\Theta_i}{\hbar}\right)^2.
\end{align}
The corresponding energy flux is $\pi k_B^2\Theta_i^2/(12\hbar)$ for each physical channel, as expected for a chiral mode with chiral central charge $c_{\rm central}=1$.

The incoming physical channels are independent, and each has zero mean excess density at the chosen chemical potential. Thus $\langle\partial_x\phi_1\partial_x\phi_2\rangle=0$, and Eq.~(\ref{eq:boson_rot}) give,
\begin{subequations}\label{eq:incoming_fermion_E_flux}
\begin{align}
J_{\psi_1} &=\frac{\pi k_B^2}{12\hbar} \left(c^2\Theta_1^2+s^2\Theta_2^2\right),\\
J_{\psi_2} &=\frac{\pi k_B^2}{12\hbar} \left(s^2\Theta_1^2+c^2\Theta_2^2\right).
\end{align}
\end{subequations}
Their sum equals the total incoming energy flux of the physical channels. The effective temperature squares specify the mean fluxes, and do not assign a thermal distribution to either refermionized mode as expected. In the following section, we use these results to calculate the heat transferred between the physical channels.

\section{Thermal tunneling current}\label{sec:thermalcurrent}

At zero voltage bias, the heat transferred from channel 1 to channel 2 is the loss of energy flux in channel 1. The energy flux in channel 1 is $J_{\rm E}^{(1)}=(u^2\hbar/4\pi):(\partial_x\phi_1)^2:$. The thermal tunneling current is defined as,
\begin{align}
    J_{Q}\equiv \langle J_{\rm E}^{(1)} \rangle_{\rm in} - \langle J_{\rm E}^{(1)} \rangle_{\rm out}.
\end{align}
Both expectation values are taken in $\rho_0$, with  the outgoing fields expressed in terms of the incoming ones through the $\mathcal{S}$-matrix Eq.~(\ref{eq:s_mat}). Writing $\Delta\langle\cdot\rangle = \langle \cdot \rangle_{\rm in} - \langle \cdot\rangle_{\rm out}$ for the incoming average minus the outgoing average, we point-split the density fields and obtain,
\begin{align}\label{eq:tunnelingheat_gen}
    J_Q &= \frac{u^2\hbar}{4\pi}\frac{4\pi^2}{e^2} \lim_{y\rightarrow x} \Big[ c^2 \Delta \langle \rho_1(x)\rho_1(y) \rangle_{\rm reg.}  \\
    &~~~+ s^2 \Delta \langle \rho_2(x)\rho_2(y) \rangle_{\rm reg.} - 2cs \Delta \langle \rho_1(x)\rho_2(y) \rangle_{\rm reg.}  \Big], \nonumber
\end{align}
where $(2\pi/e)^2\langle\rho_i\rho_j\rangle_{\rm reg.} \equiv \partial_x\partial_y\langle\xi_i\xi_j\rangle - \partial_x\partial_y\langle\xi_i\xi_j\rangle_{\rm vac.}$ is the density correlator on the indicated side of the contact. The subscript `reg.' denotes subtraction of the zero-temperature vacuum correlator before taking the $y\rightarrow x$ limit.

The first two terms in Eq.~(\ref{eq:tunnelingheat_gen}) describe the changes in the energy fluxes of the refermionized modes. The last term requires a change in their mixed density correlation. Although the incoming physical channels are independent, the rotated densities are correlated. From Eqs.~(\ref{eq:boson_rot}) and~(\ref{eq:P_def}), we find, 
\begin{align}\label{eq:mixeddensity_xi_correlation}
    \langle \rho_1(x)\rho_2(y) \rangle = \frac{cs}{u^2} \frac{e^2}{(2\pi)^2} \left[ P_{\Theta_2}(\zeta) - P_{\Theta_1}(\zeta) \right],
\end{align}
where again $\zeta=\tau_c-i(x-y)/u$. This correlation is generally nonzero for the inequivalent channels ($cs \sim (\alpha-\beta)$) considered here when $\Theta_1\ne\Theta_2$.

Using Eq.~(\ref{eq:s_mat}) we  write the outgoing densities $\rho_i^{\rm out}=e:(\psi_i^{\rm out})^\dagger\psi_i^{\rm out}:$ in terms of the product of incoming fields $\psi_i$ as,
\begin{subequations}
\begin{align}
\rho_1^{\rm out} &= \mathcal{T} \rho_1+\mathcal{R} \rho_2 +e\left( \overline{\mathcal{S}}_{11} \mathcal{S}_{12}\psi_1^{\dagger}\psi_2^{} + \mathrm{H.c.} \right), \\
\rho_2^{\rm out} &= \mathcal{R}\rho_1+\mathcal{T}\rho_2 +e\left( \overline{\mathcal{S}}_{21} \mathcal{S}_{22} \psi_1^{\dagger}\psi_2^{} + \mathrm{H.c.} \right).
\end{align}
\end{subequations}
By unitarity, $\bar{\mathcal{S}}_{21} \mathcal{S}_{22}=-\bar{\mathcal{S}}_{11} \mathcal{S}_{12}$, where $\bar{z}$ is the complex conjugate of $z$. Thus, the product $\psi_1^{\dagger}\psi_2^{}$ enter the two outgoing densities with opposite signs. Note that only products with zero net transfer contribute to the average. Therefore, the change in the mixed-density correlation is,
\begin{align}
\Delta\langle\rho_1(x)\rho_2(y)\rangle &= \mathcal{RT} \Bigl[ E_+(x,y) + E_-(x,y)  \\
&~~~~~ -\langle(\rho_1-\rho_2)(x) (\rho_1-\rho_2)(y)\rangle \Bigr], \nonumber
\end{align}
where $E_\pm(x,y)$ are the exchange correlators, Eq.~(\ref{eq:exchange_correlator}). 

The two contributions in brackets can now be compared directly. Since the difference $\rho_1-\rho_2=(e/2\pi)\partial_x(\xi_1-\xi_2)$, its incoming correlator is $\sim \alpha P_{\Theta_1}(\zeta)+\beta P_{\Theta_2}(\zeta)$, with the function $P_{\Theta}(\zeta)$ defined in Eq.~(\ref{eq:P_def}). The short distance expansion of $P_{\Theta}(\zeta)$ is,
\begin{align}
P_{\Theta}(\zeta)\big\vert_{\zeta\rightarrow 0} = \frac{1}{\zeta^2} +\frac{(\pi k_B\Theta/\hbar)^2}{3} +\mathcal{O}(\zeta^2).
\end{align}
At zero voltage bias, $E_-(x,y)=E_+(x,y)$. Expanding the exchange correlator at short distances,
\begin{align}
\frac{(2\pi u)^2}{e^2}E_+(x,y) = \frac{1}{\zeta^2} +\frac{(\pi k_B/\hbar)^2}{6} \left(\alpha\Theta_1^2+\beta\Theta_2^2\right) +\mathcal O(\zeta^2).
\end{align}
Since $\alpha+\beta=2$, the sum $E_++E_-$ and the correlator of $\rho_1-\rho_2$ have the same pole and the same finite part in the $y\rightarrow x$ limit. It follows that,
\begin{align}\label{eq:drag_cancel}
\lim_{y\to x}\Delta\langle \rho_{1}(x)\rho_{2}(y) \rangle_{\rm reg} &=\lim_{y\to x} \Delta\langle \rho_{2}(x)\rho_{1}(y) \rangle_{\rm reg}=0.
\end{align}
Thus, the mixed density contribution is the same on both sides and drops out of the transferred heat in Eq.~({\ref{eq:tunnelingheat_gen}}).

From Eq.~(\ref{eq:s_mat}), the outgoing energy flux in fermionic mode 1 is $\mathcal{T} J_{\psi_1}+\mathcal{R} J_{\psi_2}$, and likewise for mode 2. The two fluxes therefore change by equal and opposite amounts, giving the tunneling heat current $J_Q=\mathcal{R}(c^2-s^2)(J_{\psi_1}-J_{\psi_2})$. Using Eq.~(\ref{eq:incoming_fermion_E_flux}) and $(c^2-s^2)^2=\alpha\beta$, we get, 
\begin{align}\label{eq:thermal_tunneling_current}
J_Q & =\alpha\beta \mathcal{R} \frac{\pi k_B^2}{12\hbar}\left(\Theta_1^2-\Theta^2_2\right).
\end{align}
This shows that the thermal current has the Landauer form with a prefactor $\alpha\beta$ that depends on the two inequivalent channels. Consequently, for the $\nu_b=2/5$ edge, even at perfect tunneling $\mathcal R=1$, only $5/9$ of the incoming difference in energy flux is transferred. The refermionized modes are fully exchanged as follows from Eq.~(\ref{eq:s_mat}), but the hotter physical channel retains $4/9$ of its excess energy flux. This is a direct consequence of tunneling between the two inequivalent channels.

At a common reservoir temperature $\Theta$, a voltage bias $V$ in the same geometry produces an electric tunneling current $\langle I_T\rangle=GV$, with $G=\mathcal{R}G_0$ and $G_0=e^{*2}/2\pi \hbar$, as found in Ref.~\cite{batra:2023-chiral}. For a small temperature difference, $\Theta_{1,2}=\Theta \pm \Delta\Theta/2$, Eq.~\eqref{eq:thermal_tunneling_current} gives the thermal conductance $\kappa=\alpha\beta \mathcal{R}\pi k_B^2\Theta/(6\hbar)$. For $G\ne 0$, we obtain the ratio,
\begin{align}\label{eq:WF_law}
\frac{\kappa}{G\Theta} &=\alpha \beta \frac{\pi^2 k_B^2}{3e^{*2}}.
\end{align}
The anomalous Wiedemann-Franz relation obtained at weak tunneling in Ref.~\cite{batra2025anyonic} therefore holds at arbitrary contact strength.

\section{Delta-T noise}\label{sec:deltaT}

At zero voltage bias, a temperature difference drives heat between the two channels, whereas the mean electrical tunneling current vanishes. The temperature difference nevertheless changes the fluctuations of the electrical current, giving rise to delta-T noise~\cite{lumbroso2018electronic,rech2020negative}. In this section, we calculate the zero-frequency tunneling noise at arbitrary temperature difference and tunneling strength, and examine its behavior near equilibrium.

\subsection{Electric tunneling current noise}

The symmetrized zero-frequency noise of the tunneling current $I_T$ is defined as,
\begin{align}\label{eq:delta_T_def}
    S= \int_{-\infty}^{\infty}dt \langle \{ \delta I_T(t),\delta I_T (0) \} \rangle,
\end{align}
where the fluctuation $\delta I_T = I_T - \langle I_T \rangle $. Note that here the fluctuations are defined in the electric current $I_T$. We define the electric tunneling current via the local density operator across the interferometer,
\begin{align}\label{eq:deltaT_psi_in}
    I_T \equiv u \left( \varrho_1 - \varrho_1^{\rm out} \right) = u \frac{e\sqrt{\nu_1}}{2\pi} \left[ \partial_x \phi_1 - \partial_x \phi_1^{\rm out} \right]
\end{align}
where the operators with superscript `out' are computed downstream of the constrictions. Here $\varrho_i$ is the charge density in physical channel $\phi_i$, whereas the density of the $\xi_i$ modes is defined as $\rho_i=e(\partial_x\xi_i)/2\pi$. Using Eq.~(\ref{eq:s_mat}),
\begin{align}\label{eq:electriccurrent_in_fermions}
    I_T = u\frac{e^*}{e} \left[ \mathcal{R} (\rho_1 - \rho_2) - \left( e \bar{\mathcal{S}}_{11}\mathcal{S}_{12} \psi_1^{\dagger}\psi_2^{} + {\rm H.c.}\right)  \right]
\end{align}
where $\bar{z}$ is the complex conjugate of $z$.

\begin{figure}
    \centering
    \includegraphics[width=0.95\linewidth]{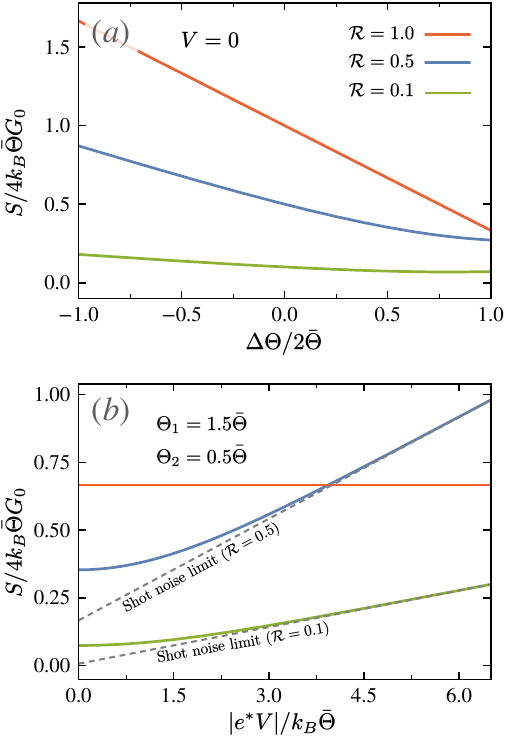}
    \caption{Zero-frequency tunneling-current noise for the $\nu_b=2/5$ edge, with $\alpha=1/3$ and $\beta=5/3$, at tunneling probabilities $\mathcal R=0.1$, $0.5$, and $1.0$. Here $G_0=e^{*2}/2\pi \hbar$ and $\bar{\Theta}=(\Theta_1+\Theta_2)/2$. (a) Dependence on the temperature difference $\Delta\Theta$ at zero voltage bias $V=0$. (b) Crossover to shot noise regime at $\Theta_1=1.5\bar\Theta$ and $\Theta_2=0.5\bar\Theta$ and varying voltage. The gray dashed lines show the shot noise limit corresponding to  $|e^*V|\gg k_B\max(\Theta_1,\Theta_2)$.}
    \label{fig:2}
\end{figure}

The density difference $(\rho_1-\rho_2)$ fluctuates even when its mean is zero. Its correlation with a single $\psi_1^{\dagger}\psi_2^{}$, or its conjugate operator, vanishes by charge conservation in the incoming channels. The noise therefore contains a density-density contribution proportional to $\mathcal{R}^2$, and an exchange contribution proportional to $|\bar{\mathcal{S}}_{11}\mathcal{S}_{12}|^2 = \mathcal {RT}$. Using Eqs.~(\ref{eq:P_def}) and (\ref{eq:exchange_correlator}), we find,
\begin{align}\label{eq:deltaT_integrals}
    S &= \frac{e^{*2}}{2\pi^2}\mathcal{R}^2 \int_{-\infty}^{\infty}dt \left[ \alpha P_{\Theta_1}(\tau_c+it) + \beta P_{\Theta_2}(\tau_c+it) \right] \nonumber \\ 
    &~~+ \frac{e^{*2}}{\pi^2}\mathcal{RT} \int_{-\infty}^{\infty}dt \left[ g_{\Theta_1}(t) \right]^{\alpha} \left[ g_{\Theta_2}(t) \right]^{\beta}
\end{align}
The two integrals can be evaluated using the standard forms. For the first, we have $\lim_{\tau_c\rightarrow 0}\int dt P_\Theta(\tau_c+it)=2\pi k_B\Theta/\hbar$~\cite{gradshteyn2014table}. For the exchange contribution, we define,
\begin{align}\label{eq:J_def}
\mathcal{J}(\Theta_1,\Theta_2) & \equiv \frac{\hbar}{\pi k_B}
\int_{-\infty}^{\infty}dt~ [g_{\Theta_1}(t)]^\alpha [g_{\Theta_2}(t)]^\beta \nonumber \\
&= \frac{2}{k_B} \int_{-\infty}^{\infty}d\epsilon~ \mathcal{A}_{\Theta_1}^{\alpha}(\epsilon) \mathcal A_{\Theta_2}^{\beta}(-\epsilon).
\end{align}
The function $\mathcal{A}_{\Theta}^p(\epsilon)$ was also used to define the occupations in Eq.~(\ref{eq:occupation_kernel_A}). Substituting the two integrals into Eq.~(\ref{eq:deltaT_integrals}) gives the zero frequency charge noise,
\begin{align}\label{eq:deltaT_noise_total}
S &= 2G_0k_B \Big[\mathcal{R}^2  \left(\alpha\Theta_1+\beta\Theta_2\right)  +\mathcal{RT}  \mathcal{J}(\Theta_1,\Theta_2) \Big],
\end{align}
where $G_0=e^{*2}/2\pi \hbar$ and $\mathcal{T}=1-\mathcal{R}$. It can be verified that at a common temperature, the function $\mathcal J(\Theta,\Theta)=2\Theta$ and using $\alpha+\beta=2$, the two terms combine to give the Johnson-Nyquist noise $S=4k_B\Theta \mathcal{R} G_0$. In Fig.~\ref{fig:2}(a), we plot $S/4 k_B \bar{\Theta} G_0 $, where $\bar{\Theta}=(\Theta_1+\Theta_2)/2$ is the average temperature, as a function of the thermal bias $\Delta\Theta/(2\bar{\Theta})$.

Away from equilibrium, it is useful to separate the noise into a weighted thermal contribution and an excess due to temperature difference. We, therefore, define $\Theta_{\rm eff}=(\alpha\Theta_1+\beta\Theta_2)/2$ and $\delta\mathcal{J}=\mathcal{J} - 2\Theta_{\rm eff}$, and reorganize the noise,
\begin{align}\label{eq:S_zeroV}
S = 4k_B \Theta_{\rm eff} \mathcal{R} G_0 + S_{\rm partition},
\end{align}
where $S_{\rm partition}$ is the partition noise generated due to temperature difference. It is given as,
\begin{align}\label{eq:S_partition}
    S_{\rm partition} & = \frac{e^{*2}k_B}{\pi\hbar} \mathcal{R}(1-\mathcal{R}) \delta\mathcal{J}(\Theta_1,\Theta_2).
\end{align}
The weighted temperature $\Theta_{\rm eff}$ specifies the thermal contribution to the noise in Eq.~(\ref{eq:S_zeroV}). For the ideal channels considered here, it can also be written as $\Theta_{\rm eff}=(\nu_2\Theta_1+\nu_1\Theta_2)/(\nu_1+\nu_2)$. In Appendix~\ref{app:Jfunc_properties}, we use the weighted arithmetic-geometric mean inequality to show that $\delta\mathcal J\geq0$. Thus the partition excess is nonnegative and vanishes at equilibrium $\Delta\Theta=0$. In the case of two constrictions, the partition noise also generates a second harmonic in the interference phase $\varphi$.

To analyze the temperature dependence of the partition noise, we expand about equilibrium while keeping $\bar\Theta$ fixed. To leading order,
\begin{align}\label{eq:deltaJ_expansion}
    \delta\mathcal{J}(\Theta_1,\Theta_2) =  \frac{\alpha\beta (\pi^2-6)}{18} \frac{(\Delta\Theta)^2}{\bar{\Theta}} + \dots
\end{align}
The partition excess thus begins at second order. However, it is important to note that the total noise, Eq.~(\ref{eq:S_zeroV}), contains a linear contribution, since $\Theta_{\rm eff} =\bar{\Theta} + (\alpha-\beta)\Delta\Theta/4$. Relative to the equilibrium noise at $\bar\Theta$, we denote the change in tunneling noise by $\Delta S \equiv S-4k_B\bar{\Theta} \mathcal{R} G_0 $ and find,
\begin{align}\label{eq:Noise_eq_expansion}
\Delta S =&  k_B \mathcal{R} G_0  (\alpha-\beta)\Delta\Theta \\
& +  \frac{k_B G_0}{\bar\Theta} \mathcal{R}(1-\mathcal{R}) \frac{\alpha\beta(\pi^2-6)}{9} (\Delta\Theta)^2 + \dots  \nonumber 
\end{align}
At fixed mean temperature, interchanging the reservoir temperatures reverses the linear correction to the tunneling noise. Its slope at $\Delta\Theta=0$ is $k_B G(\alpha-\beta)$, where $G=\mathcal R G_0$. Rebora et al.~\cite{rebora2022delta} related this term for junctions between inequivalent edges to the temperature derivative of the equilibrium noise.

Finally, we compare Eq.~(\ref{eq:Noise_eq_expansion}) with the expected charge noise due to independent fermions. We use the reference state introduced in Eq.~(\ref{eq:independence_ratio}), keeping both the exact occupations in Eq.~(\ref{eq:occupations}), and the scattering matrix in Eq.~(\ref{eq:s_mat}) unchanged. Since the fermions in this reference state are independent, the current correlator Wick factorizes and results in the Landauer-B{\"u}ttiker expression~\cite{noise-review},
\begin{align}
S_{\rm ref} &= 2G_0 \int_{-\infty}^{\infty} d\varepsilon~ \Big\{ \mathcal{R}^2 \big[ n_1(1-n_1)+n_2(1-n_2) \big] \nonumber\\
&~~~~~ +\mathcal{R}(1-\mathcal{R}) \left[n_1(1-n_2)+n_2(1-n_1)\right] \Big\}.
\end{align}
Notice that interchanging the reservoir temperatures interchanges $n_1$ and $n_2$ and therefore leaves $S_{\rm ref}$ unchanged. Therefore, its expansion close to equilibrium at fixed $\bar{\Theta}$ contains only even powers of $\Delta\Theta$,
\begin{align}\label{eq:refnoise_expansion}
\Delta S_{\rm ref}  = \frac{k_B \mathcal{R} G_0}{\bar{\Theta}} \frac{\pi^2-6}{9}(1-\alpha\beta\mathcal{R})(\Delta\Theta)^2 + \dots,
\end{align}
where $\Delta S_{\rm ref} = S_{\rm ref} - 4k_B \bar{\Theta} \mathcal{R} G_0$. Thus, in this geometry, the exact occupations do not reproduce the odd part of the noise when the incoming fermions are treated as independent. The difference comes from the connected four-point functions of the refermionized modes. Additionally, the reference state also changes the even part. See Appendix~\ref{app:refstate} for more details on the expansion of noise in the reference state close to equilibrium.

\textcolor{black}{We would like to emphasize that the noise asymmetry in Eq.~(\ref{eq:Noise_eq_expansion}) originates from the connected four-point correlations of the incoming nonequilibrium state. Rebora et al.~\cite{rebora2022delta} discussed this asymmetry in the context of counterpropagating hybrid FQH junctions. Notably, their refermionized state is also not of Gibbs form, yet Wick factorization gives a linear term in delta-T noise. This is because the tunneling operator in Ref.~\cite{rebora2022delta} involves a single refermionized mode whose propagator carries two reservoir temperatures with unequal exponents, so its occupation already records which side is hotter. In our case, the tunneling operator involves two refermionized species with mirrored weights (Eq.~\ref{eq:twopoint_psi}). Interchanging the temperatures only interchanges their occupations, and independent fermions give the same noise for either heating direction. However, the linear term comes from correlations between the two species, whereas for the single mode of Ref.~\cite{rebora2022delta} connected correlations appear only at second order in the temperature difference.}

\subsection{Noise at the drain}

The noise $S$ is defined for the charge transferred between the channels. To relate it to the currents arriving at the drains, we denote $I_{i,\rm in}$ as the incoming current in physical channel $i$ carried by $\phi_i$ mode, and $I_{{\rm D}i}$ as the outgoing edge current entering drain D$i$ in Fig.~\ref{fig:setup}. At zero frequency, charge conservation then relates the drain currents to the tunneling current $I_T$ as,
\begin{align}\label{eq:electric_drain_currents}
I_{\rm{D}1} = I_{1,\rm in} - I_T, ~~~\text{and}~~~ I_{\rm{D}2} = I_{2,\rm in} + I_T .
\end{align}
The zero-frequency drain noise is given by $S_{{\rm D}i{\rm D}j} = \int dt \langle \{ \delta I_{{\rm D}i}(t),\delta I_{{\rm D}j}(0) \} \rangle$. Since the two incoming channels are independent, the incoming noise is,
\begin{align}
 S_{ij,{\rm in}} = \int dt \langle \{ \delta I_{i,\rm in}(t),\delta I_{j,\rm in}(0) \} \rangle = 2k_B \Theta_i \sigma_i \delta_{ij},
\end{align}
where $\sigma_i = \nu_i \sigma_0$ are the conductances of the chiral channels. Recall that in our convention, $\sigma_0=e^2/2\pi\hbar$ and $G_0=e^{*2}/2\pi\hbar$. 
Because the electric tunneling current in Eq.~(\ref{eq:electriccurrent_in_fermions}) involves the fermion density difference between the two channels, the incoming current and the tunneling currents are correlated. To see this, the fermion density difference term in $\delta I_T$ can be written as $u (\rho_1-\rho_2) = (e^*/e) (\delta I_{1,\rm in}/\nu_1-\delta I_{2,\rm in}/\nu_2)$. The exchange terms $\sim \psi_2^{\dagger}\psi_1^{}$ have zero correlation with either incoming current. Therefore, the expressions $S_{i,{\rm in}; T} = \int dt \langle \{ \delta I_{i,{\rm in}}(t) ,\delta I_T(0)\} \rangle$ evaluate to,
\begin{align}
S_{1,{\rm in};T} = 2k_B\Theta_1 G,~~~\text{and}~~~ S_{2,{\rm in};T} = -2k_B\Theta_2 G,
\end{align}
where $G=G_0\mathcal{R} = e^{*2} \mathcal{R}/2\pi\hbar$. Using Eq.~(\ref{eq:electric_drain_currents}), the outgoing cross-correlation noise is,
\begin{align}
S_{{\rm D}1{\rm D}2} &= S_{1,{\rm in};T} - S_{2,{\rm in};T} - S = - \Delta S,
\label{eq:deltaT_drain_cross}
\end{align}
where $\Delta S = S - 4 k_B \bar{\Theta}\mathcal{R}G_0$. For Laughlin edges, exact relations of this type were also obtained in Ref.~\cite{zhang2026exact}. From Eq.~(\ref{eq:Noise_eq_expansion}), we see that the cross-correlation drain noise vanishes at equilibrium. Additionally, antisymmetrizing the drain cross-correlation under heating reversal selects the odd part.
For small temperature differences, it follows that,
\begin{align}
\frac{S_{{\rm D}1{\rm D}2}(\Delta\Theta) - S_{{\rm D}1{\rm D}2}(-\Delta\Theta)}{2} \simeq k_BG(\beta-\alpha)\Delta\Theta,
\end{align}
where $G=G_0\mathcal{R}$. The autocorrelation of either outgoing edge current also contains the Nyquist noise of its incoming channel. From the same relations, we find,
\begin{align}
 S_{{\rm D}i{\rm D}i} = 2k_B\Theta_i\sigma_i + S - 4k_B\Theta_i G_0\mathcal{R}.   
\end{align}
Note that at low but nonzero measurement frequencies, additional contributions to the autocorrelation are possible~\cite{batra2024different}.

\section{Finite electric and thermal bias}\label{sec:master}

We now allow the two reservoirs to have different electric potentials as well as different temperatures, $(\Theta_i,\mu_i=eV_i)$. We denote the electric bias by $V=V_1-V_2$. The voltage changes the incoming state, while the scattering relations remain unchanged.

Under the change of basis in Eq.~(\ref{eq:boson_rot}), the reservoir potentials give the following energy shifts of the refermionized modes,
\begin{subequations}\label{eq:mixed_chemicalpot}
\begin{align}
    \tilde{\mu}_1 &= e \left( c\sqrt{\nu_1} V_1 + s \sqrt{\nu_2} V_2 \right), \\ 
    \tilde{\mu}_2 &= e \left( -s\sqrt{\nu_1} V_1 + c \sqrt{\nu_2} V_2 \right).
\end{align}
\end{subequations}
Their difference sets the tunneling frequency $\hbar\omega_0 =e^*V$~\cite{batra:2023-chiral}. \textcolor{black}{If the incoming fields are written relative to their mean densities, the tunneling operator $T$ acquires a phase $\exp\left[-i\omega_0 t+i\theta(x,y)\right]$, where $\theta(x,y)=(e^*/\hbar)(V_1x/u_1-V_2y/u_2)$ and $x,y$ are the physical distances from the QPC1~\cite{batra2025anyonic}. Under equal propagation time, this additional phase simply keeps track of the time delays between the two constrictions. Indeed, under $L_i/u_i=t_0$ for $i=1,2$, one gets $\theta(L_1,L_2)=\omega_0t_0$. The phase factor at QPC2 is therefore delayed by $t_0$ as compared by QPC1, leaving $\varphi$ unchanged.}

The incoming fermion two-point functions become,
\begin{subequations}
\begin{align}
    \langle \psi_1^{\dagger}(t)\psi^{}_1(0) \rangle_{V} &= \frac{e^{i\tilde{\mu}_1 t /\hbar}}{2\pi u} \left[ g_{\Theta_1}(t) \right]^{c^2} \left[ g_{\Theta_2}(t) \right]^{s^2}, \\
    \langle \psi_2^{\dagger}(t)\psi^{}_2(0) \rangle_{V} &= \frac{e^{i\tilde{\mu}_2 t /\hbar}}{2\pi u} \left[ g_{\Theta_1}(t) \right]^{s^2} \left[ g_{\Theta_2}(t) \right]^{c^2}.
\end{align}
\end{subequations}
The voltage shifts the average densities but leaves their connected density-density correlations unchanged. Since $\langle \psi_i^{} \psi_{j}^{\dagger}\rangle_{V} =0 $ for $i\ne j$, Eq.~(\ref{eq:electriccurrent_in_fermions}) gives $\langle I_T\rangle=G_0\mathcal R V$, where $G_0=e^{*2}/2\pi \hbar$. Thus, the electrical tunneling current is independent of the reservoir temperatures.

\subsection{General charge noise relation}

We calculate the zero-frequency noise of the tunneling current using $\delta I_T=I_T-\langle I_T\rangle$, where $I_T$ is given by Eq.~(\ref{eq:electriccurrent_in_fermions}). The density-density contribution is the same as in the zero-voltage bias case. The two exchange correlators $E_+(t)$ and $E_-(t)$, however, acquire opposite phases $e^{i\omega_0t}$ and $e^{-i\omega_0t}$ respectively, so that their sum introduces an oscillatory factor $\cos(\omega_0t)$ in the noise integral. It is therefore convenient to define,
\begin{align}\label{eq:Jkernal_general_freq}
    \mathcal{J}(\omega;\{\Theta_i\}) \equiv \frac{\hbar}{\pi k_B} \int_{-\infty}^{\infty} dt e^{i\omega t} \left[ g_{\Theta_1}(t) \right]^{\alpha} \left[ g_{\Theta_2}(t) \right]^{\beta}, \\
    \mathcal{J}_V(\{\Theta_i\}) \equiv \frac{1}{2} \left[ \mathcal{J}(\omega_0;\{\Theta_i\}) + \mathcal{J}(-\omega_0;\{\Theta_i\}) \right].
\end{align}
Both functions have units of temperature, and the $V=0$ limit relates $\mathcal{J}_{V=0}(\Theta_1,\Theta_2)=\mathcal{J}(\Theta_1,\Theta_2)$ to Eq.~(\ref{eq:J_def}). The spectral representation and some useful properties of these functions are given in Appendix~\ref{app:Jfunc_properties}. 

Combining the density-density and exchange contributions to the electric noise relation, we obtain,
\begin{align}\label{eq:master_noise_total}
    S = 2 G_0 k_B \left[ \mathcal{R}^2 \left( \alpha \Theta_1 + \beta \Theta_2 \right) + \mathcal{R}(1-\mathcal{R})\mathcal{J}_V \right].
\end{align}
We now separate the partition noise from the weighted thermal contribution by writing $\delta\mathcal {J}_V = \mathcal{J}_V - 2\Theta_{\rm eff}$, where $\Theta_{\rm eff} = (\alpha\Theta_1+\beta\Theta_2)/2$. The noise $S$ then takes the form,
\begin{align}\label{eq:master_noise}
    S = 4k_B \Theta_{\rm eff}G_0 \mathcal{R} + 2G_0k_B \mathcal{R}(1-\mathcal{R})\delta \mathcal{J}_V
\end{align}
For $\alpha,\beta>0$, the function $\delta\mathcal{J}_V$ is nonnegative and vanishes only when $V=0$ and $\Theta_1=\Theta_2$ as we show in Appendix~\ref{app:Jfunc_properties}. 

Figure~\ref{fig:2} shows the tunneling noise in units of $4 k_B\bar{\Theta} G_0$. Panel~(a) shows the dependence on which reservoir is heated at $V=0$. In panel~(b), the temperatures are held fixed and the voltage is varied. At $\mathcal{R}=1$ the noise is independent of voltage. For $0<\mathcal R<1$, it is even in $V$, with a quadratic change near $V=0$ at finite temperatures. At $e^* |V|\gg k_B\max(\Theta_1,\Theta_2)$, the leading voltage-dependent term is the fractional shot noise $2e^*|\langle I_T\rangle|(1-\mathcal{R})$.

The relation to the drain currents follows from the same charge-conservation argument as at zero voltage. The mixed correlations of the incoming currents with $\delta I_T$ involve only the density fluctuations and are therefore unchanged by the voltage bias. It follows that,
\begin{align}
S_{{\rm D}1{\rm D}2} &= 2k_B G_0 \mathcal{R}(\Theta_1+\Theta_2)-S ,
\label{eq:mixed_drain_cross_noise}
\end{align}
where now the noise $S$ is the general charge noise from Eq.~(\ref{eq:master_noise}) at non-zero voltage and thermal bias. At equal temperatures $\Theta_1=\Theta_2=\Theta$, this reduces to $S_{{\rm D}1{\rm D}2}=-[S(V;\Theta,\Theta)-S(0;\Theta,\Theta)]$. The drain cross-correlation thus gives the negative of the excess tunneling noise due to voltage throughout the crossover to shot noise.

\subsection{Delta-T and shot noise crossover}

At a common reservoir temperature $\Theta_1=\Theta_2=\Theta$, the two thermal factors in Eq.~(\ref{eq:Jkernal_general_freq}) combine using $\alpha+\beta=2$. The integral then evaluates to,
\begin{align}
    \lim_{\Theta'\rightarrow \Theta} \mathcal{J}(\omega;\Theta,\Theta')&= \frac{2\hbar\omega/k_B}{1-\exp\left( - \hbar\omega/k_B \Theta \right)}, \\
    \lim_{\Theta'\rightarrow \Theta} \mathcal{J}_V(\Theta,\Theta')&= \frac{e^* V}{k_B} \coth\left( \frac{e^* V}{2k_B \Theta} \right)
\end{align}
Substituting into Eq.~(\ref{eq:master_noise_total}) recovers the voltage-biased noise relation obtained previously~\cite{batra:2023-chiral}. On the other hand, at unequal temperatures and $V=0$, the function $\mathcal{J}_V$ reduces to Eq.~(\ref{eq:J_def}), giving the delta-T noise computed earlier in Eq.~\eqref{eq:deltaT_noise_total}.

When both biases are present, the homogeneity of $\mathcal{J}_V$ implies that $\mathcal{J}_V/\bar{\Theta}$ depends on the biases through the ratios $\Delta{\Theta}/(2\bar{\Theta})$ and $e^*V/(k_B\bar{\Theta})$ (see Appendix~\ref{app:Jfunc_properties}). The tunneling noise is,
\begin{align}
    \frac{S}{4 k_B \bar{\Theta} G_0} &= \mathcal{R}^2\left[ 1 + \frac{(\alpha-\beta)}{2} \frac{\Delta\Theta}{2\bar{\Theta}} \right] \nonumber \\
    &~~~ + \mathcal{R}(1-\mathcal{R}) \frac{\mathcal{J}_V(\Theta_1,\Theta_2)}{2\bar{\Theta}}.
\end{align}
Near equilibrium, $e^*|V|\ll k_B \bar{\Theta}$ and $|\Delta\Theta|\ll \bar{\Theta}$, the function $\delta \mathcal{J}_V=\mathcal{J}_V - 2\Theta_{\rm eff}$ has the expansion,
\begin{align}\label{eq:JV_expansion}
\frac{\delta \mathcal{J}_V}{\bar{\Theta}} = \frac{e^{*2}V^2}{6k^2_B \bar{\Theta}^2} + \frac{2\alpha\beta(\pi^2-6)}{9} \frac{\Delta\Theta^2}{4\bar{\Theta}^2} + \dots
\end{align}
Thus both biases contribute quadratically to the leading partition noise. Note that the term linear in $\Delta\Theta$ in the total noise comes from the first term in Eq.~(\ref{eq:master_noise}).

To follow the crossover in Fig.~\ref{fig:2}(b), we now keep $\Theta_i$ fixed and vary $V$. The change from the zero-voltage delta-T noise is proportional to $\mathcal{J}_V - \mathcal{J}(\Theta_1,\Theta_2)$, which is even in $V$ and nonnegative (see Appendix~\ref{app:Jfunc_properties}). In the regime $e^*|V| \gg k_B\max(\Theta_1,\Theta_2)$, the function $\mathcal{J}_V$ approaches $\mathcal{J}_V\simeq e^*|V|/k_B$. Using $\langle I_T \rangle=G_0\mathcal R V$, Eq.~(\ref{eq:master_noise_total}) then gives,
\begin{align}
S &\simeq 2e^*(1-\mathcal R)|\langle I_T \rangle|
  +4k_BG_0\mathcal R^2\Theta_{\rm eff}.
\label{eq:mixed_high_voltage}
\end{align}
The first term is the fractional shot noise, with partition factor $1-\mathcal{R}$. The second is the contribution from the incident density fluctuations.

\subsection{Energy and heat currents}

At non-zero applied voltage bias, it is necessary to distinguish the transferred energy from heat measured relative to a reservoir potential. We therefore keep both electric potentials $V_1$ and $V_2$ explicit in this calculation. The voltage shifts the mean density of each mode without changing its density fluctuations. Since $\langle \partial_x \xi_i \rangle_V = \tilde{\mu}_i/u\hbar $, Eq.~(\ref{eq:incoming_energy_flux_psi}) gives the incoming energy fluxes,
\begin{subequations}
\begin{align}
    J_{\psi_1} &= \frac{\pi k_B^2}{12\hbar}\left( c^2\Theta_1^2 +s^2\Theta_2^2 \right) + \frac{\tilde{\mu}_1^2}{2h}, \\
    J_{\psi_2} &= \frac{\pi k_B^2}{12\hbar}\left( s^2\Theta_1^2 +c^2\Theta_2^2 \right) + \frac{\tilde{\mu}_2^2}{2h}.
\end{align}
\end{subequations}

The local mixed-density term in the physical energy flux is invariant under the scattering rotation (see Appendix~\ref{app:pointsplitting}). Its contribution to the physical energy flux is therefore the same before and after tunneling. The rate of energy lost $\Delta J_E$ by channel 1 to channel 2 is,
\begin{align}
    \Delta J_{E} &= (c^2-s^2)\mathcal{R}(J_{\psi_1}-J_{\psi_2}) \nonumber \\
    &= J_Q + \frac{\langle I_T\rangle}{2} \left( \beta V_1 + \alpha V_2 \right)
\end{align}
where $J_Q$ is the zero-voltage heat current given by Eq.~(\ref{eq:thermal_tunneling_current}). 

We measure the heat flux in physical channel $i$ relative to its incoming reservoir potential $V_i$ and denote its change from before to after tunneling by $\delta J_{Q,i}=J_{Q,i}^{\rm out}-J_{Q,i}^{\rm in}$. Channel 1 loses energy at rate $\Delta J_E$ and charge at rate $\langle I_T\rangle$. Subtracting the electrical work at the respective potentials gives,
\begin{subequations}\label{eq:mixed_physical_heat}
\begin{align}
\delta J_{Q,1} &=-\Delta J_E+V_1\langle I_T\rangle =-J_Q+\frac{\alpha}{2}\langle I_T\rangle V,\\
\delta J_{Q,2} &=\Delta J_E-V_2\langle I_T\rangle =J_Q+\frac{\beta}{2}\langle I_T\rangle V.
\end{align}
\end{subequations}
The temperature bias transfers heat from one channel to the other and cancels in the sum. The remaining heat is the Joule power $\langle I_T\rangle V=G_0\mathcal R V^2$. Relative to their incoming reservoir potentials, channels 1 and 2 carry fractions $\alpha/2$ and $\beta/2$ of this power, respectively.

\section{Conclusions and discussion}\label{sec:conclusions}

In 1928, Johnson reported measurements of voltage fluctuations across a conductor in thermal equilibrium~\cite{johnson1928thermal}. In the paper immediately after, Nyquist obtained a relation between the electrical noise and temperature of the conductor from a rather simple consideration of heat exchange~\cite{nyquist1928thermal}. Consider two resistors connected to one another. Voltage fluctuations in one resistor generate a current that dissipates heat in the other. Of course, the same argument applies to the second resistor, and at equal temperatures, the two resistors must exchange equal amounts of energy on average. This observation formed the basis of Nyquist's derivation of the equilibrium charge noise~\cite{noise-review}.

What happens when the two conductors are maintained at different temperatures? In a mesoscopic conductor with energy independent transmission, the thermal contribution to the charge noise is given by the Nyquist formula at the average temperature of the reservoirs~\cite{noise-review}. Moreover, the partitioning of electrons at a constriction gives rise to excess noise. Indeed, such delta-T noise was observed in atomic-scale junctions~\cite{lumbroso2018electronic} and later in quantum Hall circuits~\cite{sivre2019electronic}. For independent electrons in a two-terminal conductor with fixed transmission probabilities, interchanging the reservoir temperatures reverses the heat current but leaves the charge noise unchanged.

In this work, we considered heat exchange and charge noise between two inequivalent copropagating channels on a single edge of a fractional quantum Hall state. At first sight, one might expect a similar situation here. Indeed, quasiparticle tunneling between the two channels admits an exact description in terms of free fermion scattering~\cite{batra:2023-chiral}. Moreover, interchanging the reservoir temperatures simply interchanges the occupations of the two refermionized modes. However, the two modes are not independent. Each receives fluctuations from both reservoirs, and their higher correlations do not follow from their occupations alone. However, the incoming state remains Gaussian exclusively in the bosonic variables, which allowed us to calculate these correlations and obtain the exact heat current and charge noise at arbitrary tunneling strength.

Interestingly, at zero voltage bias, the mean heat current retains the Landauer form. For the $\nu_b=2/5$ edge considered, even a complete exchange of the refermionized modes transfers only $5/9$ of the difference in the incoming energy fluxes. The charge noise, on the other hand, depends on which channel is heated. At fixed mean temperature, the term linear in the temperature difference probes connected four-point correlations of the incoming fermions and is absent for independent fermions with the same occupations. Finally, we extended the calculations to include a simultaneous voltage bias and obtained the crossover to fractional shot noise.

An important assumption common to the two geometries we considered is that the two channels reach the first constriction in the thermal states prepared by their respective reservoirs. Copropagating channels can, however, exchange energy without exchanging charge~\cite{le2010energy}. It would thus be interesting to vary the distance over which the two channels copropagate before reaching the constriction and examine whether the heat current and the heating asymmetry in the noise decay over the same length scale. On the theoretical side, this requires extending the present treatment to include interchannel interactions along the incoming edge~\cite{spanslatt2026}.

\section*{Acknowledgments}

The author is especially grateful to Dima Feldman and Titus Neupert for many valuable discussions throughout this work and for their careful reading of the manuscript. The author also thanks In{\`e}s Safi, Gwendal F{\`e}ve, Moty Heiblum, Zezhu Wei, Yuval Ronen, Mitali Banerjee, and  Fran{\c{c}}ois Parmentier for insightful discussions that helped shape this work. The author also acknowledges the use of Claude Opus 5.5 for suggestions on the presentation of the manuscript and improving the sentence structure. This work was supported by the Swiss National Science Foundation through a Consolidator Grant iTQC, Grant no. TMCG-2\textunderscore213805.

\appendix

\section{General Jain fillings}\label{app:setup_and_RG}

In the main text, we conisder quasiparticle tunneling between two adjacent channels on a $\nu_{\rm b}=2/5$ edge. Our construction generalizes to the particle-like Jain states at $\nu_{\rm b}=n/(2n p_{\Phi}+1)$, where $n\geq 2$ is the number of copropagating edge channels and $2p_{\Phi}\in 2\mathbb{Z}^+$ is the number of flux quanta attached to each electron in the composite fermion description~\cite{jainbook}.

Consider a pair of adjacent channels separated by an incompressible strip at filling $\nu=k/(2kp_{\Phi}+1)$, with $1\leq k<n$. The conductance of each channel is $\sigma_i=\nu_i\sigma_0$, where $\sigma_0=e^2/2\pi \hbar$ and $\nu_i$ are the filling discontinuities across that channel, and are given by,
\begin{subequations}
\begin{align}
\nu_1 &= \frac{1}{\left[2p_{\Phi}(k-1)+1\right] (2k p_{\Phi} +1)},\\
\nu_2 &= \frac{1}{(2k p_{\Phi} +1)\left[2p_{\Phi} (k+1)+1\right]}.
\end{align}
\end{subequations}
In the main text, we considered a particular case with $k=1$ and $p_{\Phi}=1$ that corresponds to $\nu_1=1/3$ and $\nu_2=1/15$ copropagating channels. 
We describe the two chiral channels by boson fields $\phi_i$ that obey the same normalized commutation algebra as in Eq.~(\ref{eq:phi_commutation}). Thier fillings $\nu_i$ enter through the charge densities, $\varrho_i = e\sqrt{\nu_i} \partial_x\phi_i/(2\pi)$.

The intervening FQH strip supports the fundamental quasiparticle charge of $e^* =e/(2k p_{\Phi}+1)$. The operator that transfers this charge from the outer channel to the inner channel at a constriction is,
\begin{align}\label{eq:app_gen_tunneling_op}
T(x) = \mathcal{F}^{}_1\mathcal{F}_2^{\dagger} :e^{i\sqrt{\alpha}\phi_1(x)}: :e^{-i\sqrt{\beta}\phi_2(x)}:
\end{align}
The vertex coefficients are fixed by the transferred charge, and are given by,
    \begin{align}
        \alpha = \frac{2p_{\Phi}(k-1)+1}{2k p_{\Phi} +1}, ~~~\text{and}~~~\beta = \frac{2p_{\Phi}(k+1)+1}{2k p_{\Phi} +1}.
    \end{align}
Indeed, one can see that $\alpha+\beta=2$ that reflects the scaling dimension of the tunneling operator. Using the field rotation in Eq.~(\ref{eq:boson_rot}) leads to a fermion bilinear representation as presented for the special case of $\nu_{\rm b}=2/5$ in the main text.

\subsection{Scaling dimensions and marginality of tunneling}

To see why dimension $\Delta=1$ is the smallest possible scaling dimension for a local tunneling operator in this setting, consider a vertex $\mathcal{V}(x)\sim :\exp[i\sum_j\lambda_j\phi_j(x)]:$. Its zero temperature two-point function at the constriction scales as $\langle\mathcal{V}^{}(t)\mathcal{V}^{\dagger}(0)\rangle\sim t^{-2\Delta}$, with $\Delta=\sum_j|\lambda_j|^2/2$. Since both channels copropagate, their contributions to the equal-time exchange phase enter with the same sign. The algebra Eq.~(\ref{eq:phi_commutation}) then gives, for $x\neq y$,
\begin{align}
\mathcal{V}(x)\mathcal{V}(y)  =  \mathcal{V}(y)\mathcal{V}(x) \exp \left[ -i2\pi \Delta \text{sgn}(x-y)  \right].
\end{align}
For counterpropagating modes, the exchange phase would instead depend on the difference of the right and left moving contributions, that is, on the conformal spin $\sim (h-\bar{h})$ rather than the scaling dimension $\sim (h+\bar{h})$. Here, $h$ and $\bar{h}$ denote the holomorphic and antiholomorphic conformal weights respectively. Since the tunneling operator is a local bosonic term in the Hamiltonian, its exchange phase must be trivial. This constraints the phase,
\begin{align}
e^{2\pi i \Delta} = 1 ~~ \Rightarrow ~~ \Delta \in \mathbb{Z}.
\end{align}
The smallest nonzero value allowed by this condition is $\Delta=1$, and it is realized by the tunneling operator, Eq.~(\ref{eq:app_gen_tunneling_op}), in the present geometry.

A local process that transfers $m$ identical quasiparticles carries a charge $m e^*$, and its tunneling operator is given by,
\begin{align}
T_m(x) \propto \left(\mathcal{F}^{}_1\mathcal{F}_2^{\dagger}\right)^m :e^{im\sqrt{\alpha}\phi_1(x)}: :e^{-im\sqrt{\beta}\phi_2(x)}:.
\end{align}
The scaling dimension $\Delta_m$ of this operator is therefore,
\begin{align}
2\Delta_m = \alpha m^2 +\beta m^2 = 2m^2 ~~\Rightarrow ~~ \Delta_m = m^2 .
\end{align}
Thus the tower of scaling dimensions $\Delta= 1,4,9,\dots$ are the same for every adjacent pair of copropagating modes in $\nu_{\rm b}=n/(2np_{\Phi} +1)$. Let $g_m$ denote the dimensionless coupling associated with the tunneling amplitude $\Gamma_m$. Under a rescaling of the short-time cutoff $\tau_c\to b\tau_c$, its flow to linear order about $\Gamma_m=0$ is,
\begin{align}
\frac{d g_m}{d\ln b} = (1-\Delta_m) g_m = (1-m^2) g_m.
\end{align}
Processes transferring $m\geq 2$ quasiparticles are therefore irrelevant at low energies. Single quasiparticle tunneling is marginal to this order.

\section{Deviations from equal propagation times}\label{app:equalproptime}

For a single constriction, the coordinate rescaling in Sec.~\ref{sec:setup_conventions} places the contact at the origin of both channels for arbitrary velocities $u_1$ and $u_2$. With two constrictions, the same choice need not place the second contact at a common rescaled coordinate. Let $t_i=L_i/u_i$ denote the propagation time between the constrictions along channel $i$. Their difference is,
\begin{align}
    \delta t &= \frac{L_1}{u_1}-\frac{L_2}{u_2}.
\end{align}
When $\delta t\ne 0$, the local fermion bilinear representation of the tunneling operator no longer holds, however, one may resort to perturbation theory in the weak tunneling limit~\cite{batra2025anyonic}. Here we consider a small mismatch $(\delta t\ne 0)$ at fixed, but otherwise arbitrary, contact strengths.

Let us define the distances $l = ut_2$ and $a= u \delta t$, such that the second constriction couples the channel $\phi_1$ at $l+a$ to the channel $\phi_2$ at $l$. Its vertex operator is,
\begin{align}
    \mathcal{V}_2(a) = \frac{\mathcal{F}^{}_1\mathcal{F}_2^{\dagger}}{2\pi \ell_c} :e^{i\sqrt{\alpha}\phi_1(l+a)-i\sqrt{\beta}\phi_2(l)}: ,
\end{align}
where $\ell_c=u\tau_c$ is the spatial cutoff. Under equal propagation time, $a=0$ and the exponent is $\sim [\xi_1(l)-\xi_2(l)]$, giving $\mathcal{V}_2(0)=\psi_2^{\dagger}(l)\psi_1^{}(l)$ together with the Klein factor convention of the main text. For $a \ne 0$, the fields $\psi_i$ are still well defined, the tunneling operator at the second constriction, however, becomes nonlocal.

As we move away from the equal propagation times condition, we expand the field $\phi_1(l+a)$ about $a=0$ inside the normal-ordered vertex operator. The term linear in $a$ introduces the factor $\sim \partial_x\phi_1(l)$ inside the normal ordering. Since $\partial_x:e^{i\xi_j}:~= i:(\partial_x\xi_j)e^{ i\xi_j}:$, the $\partial_x\xi_j$ terms give derivatives of $\psi_j$ using $\phi_1=c\xi_1-s\xi_2$ and Eq.~\eqref{eq:refermion}. Up to leading order, we obtain,
\begin{align}\label{eq:app:tunneling_op_expansion}
    \mathcal{V}_2(a) \simeq \mathcal{V}_2(0) + a\sqrt{\alpha}\left[ c \psi_2^{\dagger}\partial_x\psi_1^{} +s (\partial_x \psi_2^{\dagger} )\psi_1^{} \right],
\end{align}
where all fields on the right are evaluated at $l$. 

The derivative raises the scaling dimension from 1 to 2. For a dimensionless coupling $g_{\delta t}$ to the derivative term, the RG equation is therefore,
\begin{align}
    \frac{d g_{\delta t}}{d\ln b} &= -g_{\delta t}.
\end{align}
Equivalently, at a probe energy $E$, the additional derivative gives a correction of order $|a|E/(\hbar u)=|\delta t|E/\hbar$ to the local vertex operator. Temperature and voltage bias set the relevant energy scales $\sim k_B\Theta_i$ and $e^*|V|$. The low-energy expansion thus requires,
\begin{align}
    \frac{|\delta t|}{\hbar}
    \max\!\left(k_B\Theta_1,k_B\Theta_2,|e^*V|\right) &\ll 1 .
\end{align}
Note that this condition holds at arbitrary contact strength. It estimates when the propagation mismatch is unresolved. To determine how this term modifies the exact results of the main text, one must evaluate how the correction term in Eq.~(\ref{eq:app:tunneling_op_expansion}) contributes to the mean heat current and the charge noise.

\section{Point splitting procedure and OPEs for the refermionized fields}\label{app:pointsplitting}

In this appendix, we derive the density and energy density of the refermionized modes by point splitting~\cite{vondelft1998:bosonization}. In the rescaled coordinates, both modes propagate to the right with velocity $u$. We use Eq.~(\ref{eq:refermion}) as the definition of the refermionized mode where $\ell_c = u\tau_c$ and $\eta_i^{\dagger}\eta_{i}^{}=1$. Normal ordering is with respect to the zero-temperature vacuum at zero chemical potential. At equal times, we set $x_2=x+r/2$ and $x_1=x-r/2$, and for convenience, denote $D_i(x,r)\equiv \psi_i^{\dagger}(x_2)\psi_i^{}(x_1)$. The product of the two normal ordered vertices gives~\cite{difrancesco1997:conformal},
\begin{align}
    D_i(x,r) &= \frac{\eta_i^{\dagger}\eta_i^{}}{2\pi \ell_c} :e^{-i\xi_i(x_2)}::e^{i\xi_i(x_1)}:\\
    & = \frac{e^{\langle \xi_i(x_2)\xi_i(x_1) \rangle_{\rm vac.}}}{2\pi \ell_c} :e^{-i\left[ \xi_i(x_2) - \xi_i(x_1) \right]}:
\end{align}
The rotation to the $\xi_i$ fields is orthognal, so their vacuum correlator is diagonal. The time difference is $-r/u$ and, 
\begin{align}
    \langle \xi_i(x_2)\xi_j(x_1) \rangle_{\rm vac.} & = \delta_{ij}\ln \left( \frac{\tau_c}{\tau_c -ir/u} \right)\\
    & = \delta_{ij} \ln \left( \frac{\ell_c}{\ell_c - ir} \right).
\end{align}
Thus the vacuum part of $D_i(x,r)$ is $\sim \left[ 2\pi (\ell_c -i r) \right]^{-1}$. Expanding $\xi_i(x_2)-\xi_i(x_1)$ about the separation $r$ gives,
\begin{align}
    \xi_i(x_2) - \xi_i(x_1) = r\partial_x\xi_i(x)+ \frac{r^3}{24} \partial_x^3 \xi_i(x) + \mathcal{O}(r^5).
\end{align}
The OPE at nonzero $r$ is therefore,
\begin{align}\label{eq:psipsi_OPE}
    D_i(x,r) = \frac{i}{2\pi r}  + \frac{1}{2\pi} \partial_x \xi_i(x) - \frac{ir}{4\pi} :\left( \partial_x\xi_i(x) \right)^2: + \mathcal{O}(r^2) 
\end{align}
We now denote the vacuum subtracted product by $D_i^{\rm reg}(x,r)$. The constant term gives the charge density $\rho_i$ of the rotated mode,
\begin{align}
    \rho_i(x) &= e:\psi_i^{\dagger}\psi_i^{}: (x) = e\lim_{r\rightarrow 0}D_i^{\rm reg}(x,r)\\
    & = \frac{e}{2\pi} \partial_x\xi_i(x).
\end{align}

The term linear in $r$ gives the energy density. At a fixed midpoint $x$, $2\partial_r = \partial_{x_2}-\partial_{x_1}$, so that,
\begin{align}
    2\partial_r D_i(x,r) = \partial_{x_2}\psi_i^{\dagger}(x_2) \psi_i^{}(x_1) - \psi_i^{\dagger}(x_2)\partial_{x_1}\psi_i^{}(x_1).
\end{align}
The local Hamiltonian energy density is then,
\begin{align}
    \mathcal{H}_i(x) &= iu\hbar \lim_{r\rightarrow 0} \partial_r D_i^{\rm reg}(x,r)\\
    &= -\frac{iu\hbar}{2} :\left[ \psi_i^{\dagger}\partial_x\psi_i^{} - \left( \partial_x\psi_i^{\dagger}\right) \psi_i^{} \right]:\\
    & = \frac{u\hbar}{4\pi} :\left( \partial_x \xi_i \right)^2:.
\end{align}
Integrating by parts and dropping the boundary term gives $H_0= -iu\hbar \sum_i \int dx :\psi_i^{\dagger} \partial_x \psi_i^{}:$, and the energy flux of a right-moving mode is $u\mathcal{H}_i$. 

For a physical mode $\phi_i$ at zero voltage, let $a_i=\pi k_B \Theta_i/\hbar$ and $\zeta=\tau_c -ir/u$. Differentiating its boson correlator and subtracting the vacuum pole gives,
\begin{align}
    u^2 \langle : \left( \partial_x \phi_i \right)^2 : \rangle_{\Theta_i} = \lim_{\zeta\rightarrow 0}\left[ \frac{a_i^2}{\sin^2(a_i \zeta)} - \frac{1}{\zeta^2} \right] = \frac{a_i^2}{3},
\end{align}
A chemical potential $\tilde{\mu}_i$ multiplies the incoming fermion correlator by $\exp\left(-i\tilde{\mu}_i r/u\hbar\right)$. Its quadratic term in $r$, multiplied by the vacuum pole in Eq.~(\ref{eq:psipsi_OPE}), adds $\tilde{\mu}_i^2/2h$ to the energy flux. 

FInally, we consider the mixed density in the coincidence limit. Different fermion species have no mutual vacuum contractions. With the individual densities normal ordered as above, their local product is,
\begin{align}
    \left[\rho_1\rho_2 \right]_{\rm reg}(x) \equiv e^2 :\psi_1^{\dagger}\psi_2^{\dagger}\psi_2^{}\psi_1^{}:(x) ,
\end{align}
where $\left[\rho_1\rho_2\right]_{\rm reg}$ denote the coincidence limit of the point split mixed product after vacuum subtraction. For the energy independent $\mathcal{S}$-matrix, $\psi^{\rm out}_i = \sum_j\mathcal{S}_{ij}\psi_j$. Fermion anticommutation gives $\psi_2^{\rm out}\psi_1^{\rm out} = \left({\rm det}\mathcal{S}\right) \psi^{}_2\psi^{}_1$. The vacuum is invariant under this rotation, and unitarity gives $|\det \mathcal{S}|^2=1$. It follows that,
\begin{align}
    \left[ \rho_1^{\rm out} \rho_2^{\rm out}\right]_{\rm reg}(x) = \left[ \rho_1^{\rm} \rho_2^{\rm}\right]_{\rm reg}(x).
\end{align}
Therefore, the change of the local mixed density across the contact vanishes.

\section{Properties of the function $\mathcal{J}_V$ }\label{app:Jfunc_properties}

In this appendix, we derive the scaling properties of $\mathcal{J}$ and its expansion about equilibrium. We also show that $\delta\mathcal{J}_V$ is nonnegative.

\subsection{Homogeneity and integral representation}

Using the function $\mathcal{A}_{\Theta}^p(\varepsilon)$ introduced in Eq.~(\ref{eq:occupation_kernel_A}), we write Eq.~(\ref{eq:Jkernal_general_freq}) as a convolution,
\begin{align}\label{eq:App:J_conv}
    \mathcal{J}(\omega;\Theta_1,\Theta_2) = \frac{2}{k_B}\int_{-\infty}^{\infty}d\varepsilon \mathcal{A}_{\Theta_1}^{\alpha}(\varepsilon)\mathcal{A}_{\Theta_2}^{\beta}(-\hbar\omega -\varepsilon).
\end{align}
Each function $\mathcal{A}_{\Theta}^{p}(\varepsilon)$ is nonnegative, so $\mathcal{J}(\omega;\Theta_1,\Theta_2) \geq 0$. At a common temperature $\Theta$, the two exponents of $g_{\Theta}(t)$ in Eq.~(\ref{eq:occupation_kernel_A}) combine using $\alpha+\beta=2$. The convolution in Eq.~(\ref{eq:App:J_conv}) therefore gives $\mathcal{J}(\omega;\Theta,\Theta)=(2/k_B)\mathcal{A}_\Theta^2(-\hbar\omega)$, where $\mathcal{A}_\Theta^2(\varepsilon)=\varepsilon/[\exp(\varepsilon/(k_B\Theta))-1]$. In particular, under equilibrium $\mathcal{J}(0;\Theta,\Theta)=2\Theta$. 

The homogeneity of $\mathcal{J}$ follows directly from Eq.~(\ref{eq:occupation_kernel_A}). For $\lambda>0$, the function $\mathcal{A}^p_{\Theta}(\varepsilon)$ obeys,
\begin{align}
\mathcal{A}_{\lambda\Theta}^{p}(\lambda\varepsilon)=\lambda^{p-1}\mathcal{A}_{\Theta}^{p}(\varepsilon),~~~~~~~\lambda>0.
\end{align}
Rescaling the integration variable in Eq.~\eqref{eq:App:J_conv}, we obtain,
\begin{align}
    \mathcal{J}(\lambda\omega; \lambda \Theta_1,\lambda \Theta_2) = \lambda\mathcal{J}(\omega; \Theta_1,\Theta_2).
\end{align}
Differentiating with respect to $\lambda$ at $\lambda=1$ gives,
\begin{align}
(\omega\partial_{\omega}+\Theta_1\partial_{\Theta_1}+\Theta_2\partial_{\Theta_2})\mathcal{J} = \mathcal{J}.
\end{align}
The symmetrized function $\mathcal{J}_V$ obeys the same scaling relation when all the biases, $V$, $\Theta_i$, are rescaled together. At zero voltage, we write $\mathcal{J}(\Theta_1,\Theta_2)\equiv\mathcal{J}(0;\Theta_1,\Theta_2)$, and the relation reduces to, 
\begin{align}
    \Theta_1 \partial_{\Theta_1}\mathcal{J} + \Theta_2 \partial_{\Theta_2} \mathcal{J} = \mathcal{J}.
\end{align}
This scaling relation simplifies the expansion of $\mathcal{J}$ close to equilibrium.

\subsection{Expansion around equal temperatures}

We now look at the function $\mathcal{J}$ around its equal temperature limit. Let $\Theta_{1,2} = \bar{\Theta} \pm \Delta \Theta/2$, at a fixed $\bar{\Theta}$. Differentiating the homogeneity equation for $\mathcal{J}$, and using $\mathcal{J}(\Theta,\Theta)=2\Theta$, we get,
\begin{align}
    \left( \partial_{\Theta_1} \mathcal{J} + \partial_{\Theta_2} \mathcal{J} \right) \big\vert_{\rm eq.} = 2, \\
    \partial^2_{\Theta_1} \mathcal{J}\big\vert_{\rm eq.} = \partial^2_{\Theta_2}\mathcal{J}\big\vert_{\rm eq.} = - \partial_{\Theta_1}\partial_{\Theta_2}\mathcal{J}\big \vert_{\rm eq.}.
\end{align}
It is therefore sufficient to evaluate the first two derivatives with respect to $\Theta_1$. The expansion reads,
\begin{align}
    \mathcal{J}(\Theta_1,\Theta_2) &= 2\bar{\Theta} + \Delta\Theta \left[ \partial_{\Theta_1} \mathcal{J} \big\vert_{\rm eq.} - 1 \right] \nonumber \\
    &~~~~~+ \frac{(\Delta \Theta)^2}{2} \partial^2_{\Theta_1}\mathcal{J} \big\vert_{\rm eq.} + \mathcal{O}\left( \Delta\Theta^3 \right).
\end{align}
To compute these derivatives, we introduce variables $a_{i}= \pi k_B \Theta_i/\hbar$, $z_i = a_i (\tau_c + i t)$, and $F=\left[ g_{\Theta_1} \right]^{\alpha}\left[ g_{\Theta_2} \right]^{\beta}$. Differentiating $F$ gives,
\begin{align}
    \partial_{\Theta_1} F &= \frac{\alpha F}{\Theta_1} \left( 1 - z_1 \cot z_1 \right), \\
    \partial^2_{\Theta_1} F &= \frac{\alpha F}{\Theta_1^2} \left[ \alpha \left( 1 - z_1 \cot z_1 \right)^2 + z_1^2 \csc^2 z_1 -1  \right].
\end{align}
At equilibrium $F=a^2\csc^2 z$, where $a=\pi k_B \bar{\Theta}/\hbar$ and $z=a(\tau_c+it)$. It is useful to define the dimensionless integral,
\begin{align}
    \mathcal{I}[f] \equiv \int_{-\infty}^{\infty} dt ~af(z) \csc^2 z.
\end{align}
We can then write the two derivatives of $\mathcal{J}$ as,
\begin{align}
    \partial_{\Theta_1} \mathcal{J}\big\vert_{\rm eq.} &= \alpha \big[ \mathcal{I}[1] - \mathcal{I}[z\cot z] \big], \\
    \partial^2_{\Theta_1} \mathcal{J}\big\vert_{\rm eq.} &= \frac{\alpha}{\bar{\Theta}} \Big[ (\alpha - 1) \mathcal{I}[1] + (\alpha+1) \mathcal{I}[z^2 \csc^2 z] \nonumber \\
    &~~~~~~~~  - \alpha \mathcal{I}[z^2] - 2\alpha \mathcal{I}[z\cot z] \Big].
\end{align}

The contour runs upwards along $\operatorname{Re}z=a\tau_c>0$. For $\mathcal{I}[1]$, we integrate $\csc^2 z$ directly giving $\mathcal{I}[1]=2$. For $\mathcal{I}[z^2]$, the factor $z^2$ cancels the pole at the origin, so the contour can be moved to the imaginary axis. This gives,
\begin{align}
    \mathcal{I}[z^2] &= \int_{-\infty}^{\infty} dx \frac{x^2}{\sinh^2 x} = \frac{\pi^2}{3}.
\end{align}
For the remaining two integrals, we keep $\tau_c>0$ and integrate by parts along the original contour. Using $\partial_z\csc^2 z=-2\cot z\,\csc^2 z$ for the first and $\partial_z(\cot z\,\csc^2 z)=2\csc^2 z-3\csc^4 z$ for the second, 
\begin{align}
\mathcal{I}[z\cot z] &= 1, \\
\mathcal{I}[z^2 \csc^2 z] &= \frac{2}{3}\mathcal{I}[z^2] +\frac{2}{3}\mathcal{I}[z\cot z] =2\frac{(\pi^2+3)}{9}.
\end{align}
Substituting the integrals, we get $\partial_{\Theta_1}\mathcal{J}\big\vert_{\rm eq.} = \alpha$ and $\partial^2_{\Theta_1}\mathcal{J}\big\vert_{\rm eq.} = \alpha \beta (\pi^2- 6)/9\bar{\Theta}$. Thus, the expansion is,
\begin{align}\label{eq:App:J_expansion}
    \mathcal{J} = \alpha\Theta_1 + \beta\Theta_2 + \frac{\alpha\beta (\pi^2 - 6)}{18\bar{\Theta}} \Delta\Theta^2 + \mathcal{O}(\Delta\Theta^3).
\end{align}
The first two terms give $2\Theta_{\rm eff}$. Thus $\delta\mathcal{J}=\mathcal{J}-2\Theta_{\rm eff}$ begins at quadratic order in $\Delta\Theta$.

\subsection{Nonnegativity of $\delta\mathcal{J}_V$}

We first obtain an integral representation for $\delta\mathcal{J}_V=\mathcal{J}_V-2\Theta_{\rm eff}$. For $t>0$, let $p_i(t)=[a_i/\sinh(a_i t)]^2$, where $a_i=\pi k_B\Theta_i/\hbar$, and define $W(t) = p_1(t)^{\alpha/2}p_2(t)^{\beta/2}$. Under the limit $\tau_c\rightarrow 0^+$, the product $[g_{\Theta_1}(t)]^{\alpha}[g_{\Theta_2}(t)]^{\beta}$ tends to $-W(t)$. At the origin, however, the product has a double pole, $(\tau_c+it)^{-2}$. We therefore make the subtraction defining $\delta\mathcal{J}_V$ before taking $\tau_c\to0^+$. Using
$\hbar\int dt g_{\Theta}^2(t)/(\pi k_B)=2\Theta$, we obtain,
\begin{align}\label{eq:App:J_V_intrep}
\delta\mathcal{J}_V = \frac{2\hbar }{\pi k_B} \int_{0}^{\infty} dt \left[ \frac{\alpha p_1(t) + \beta p_2(t)}{2} - \cos(\omega_0 t) W(t) \right]  
\end{align}
The singularities cancel inside the integral. At zero voltage, the integrand vanishes as $\mathcal{O}(t^2)$ at the origin. At nonzero voltage, its limit is $\omega_0^2/2$, so the integral remains convergent. 

Since $\alpha+\beta=2$, the weighted arithmetic-geometric mean inequality gives,
\begin{align}
    \frac{\alpha p_1(t) + \beta p_2(t)}{2} \ge p_1^{\alpha/2}(t) ~p_2^{\beta/2}(t) = W(t).
\end{align}
This proves that the zero-voltage partition excess is nonnegative. Applying a voltage at the same reservoir temperatures adds,
\begin{align}
    \mathcal{J}_V - \mathcal{J} = \frac{2\hbar}{\pi k_B} \int_{0}^{\infty} dt \left[ 1- \cos\omega_0 t \right] W(t) \ge 0.
\end{align}
Thus $\delta\mathcal{J}_V \geq 0$ at arbitrary voltage and temperature bias. For $\alpha,\beta>0$, the zero-voltage partition excess vanishes only at $\Theta_1=\Theta_2$, while the voltage contribution vanishes only at $V=0$, as expected.

For the high-voltage limit, it is convenient to subtract the zero temperature pole $(\tau_c+it)^{-2}$ instead. Its Fourier transform tends to $2\pi\omega$ for $\omega>0$ and to zero for $\omega<0$. The remainder is real and even in $t$. Symmetrizing in frequency gives,
\begin{align}
    \mathcal{J}_V = \frac{\hbar |\omega_0|}{k_B} + \frac{2\hbar}{\pi k_B} \int_{0}^{\infty} dt \cos \omega_0 t  \left[ \frac{1}{t^2} - W(t) \right].
\end{align}
The function in brackets is finite at the origin and integrable at infinity. At fixed reservoir temperatures, its cosine transform therefore vanishes as $|\omega_0| \rightarrow \infty$, leaving the shot noise limit $\mathcal{J}_V \simeq e^*|V|/k_B $ used in the main text. 

The same argument also gives the part of the unsymmetrized $\mathcal{J}(\omega;\Theta_1,\Theta_2)$ that is odd in frequency. Since the remainder is even, only the zero temperature pole contributes to the difference, 
\begin{align}
    \mathcal{J}(\omega;\Theta_1,\Theta_2) - \mathcal{J}(-\omega;\Theta_1,\Theta_2) = \frac{2\hbar \omega}{k_B}.
\end{align}
Indeed, this identity holds at unequal temperatures and does not require
equilibrium detailed balance.

Finally, at fixed reservoir temperatures, expanding $[1-\cos(\omega_0t)]$ at small voltage gives,
\begin{align}
    \mathcal{J}_V - \mathcal{J} = \frac{\hbar \omega_0^2}{\pi k_B} \int_{0}^{\infty} dt ~ t^2 W(t) + \mathcal{O}(\omega_0^4).
\end{align}
For the expansion to second order in the two biases, it is sufficient to evaluate the coefficient of $\omega_0^2$ at equal temperatures. The integral then equals $\pi\hbar/6k_B \bar{\Theta}$. Combining this voltage contribution with
the zero voltage expansion in Eq.~(\ref{eq:App:J_expansion}) gives Eq.~(\ref{eq:JV_expansion}) of the main text.

\section{Noise in the independent fermion reference state}\label{app:refstate}

In this appendix, we obtain the small bias expansion of delta-T noise $S_{\rm ref.}$ in the reference state discussed in the main text. Let $f_i(\varepsilon)$ denote the Fermi function at temperature $\Theta_i$ and at the common chemical potential. In the reference state, the exchange correlator $E_{\rm ref}$ is a product of the two incoming fermion correlators in Eq.~(\ref{eq:twopoint_psi}) due to Wick factorization. At zero voltage bias, this product contains one power each of $g_{\Theta_i}$. Its zero-frequency integral is therefore the same as for two independent thermal modes with occupations $f_1$ and $f_2$. This gives,
\begin{align}
\int_{-\infty}^{\infty} d\varepsilon &~\big[n_1(1-n_2)+n_2(1-n_1)\big] \nonumber \\
&~~~~~~ =\int_{-\infty}^{\infty} d\varepsilon~ \big[f_1(1-f_2)+f_2(1-f_1)\big].
\end{align}
This equality holds for the integrals. Indeed, the occupations $n_i$ are not themselves Fermi functions but are given in Eq.~(\ref{eq:occupations}). Since $\int d\varepsilon ~ f_i(1-f_i) = k_B\Theta_i$, we can write the reference noise as,
\begin{align}
S_{\rm ref.} &=  4k_B \bar{\Theta} G_0 \mathcal{R}
 + 2G_0 \mathcal{R} \int_{-\infty}^{\infty} d\varepsilon~ (f_1-f_2)^2 \nonumber \\
&~~~~~~~~~~~~~~~~~~~~ - 2G_0 \mathcal{R}^2\int_{-\infty}^{\infty} d\varepsilon ~(n_1-n_2)^2 .
\end{align}
At fixed $\bar{\Theta}$, both occupation differences are odd in $\Delta\Theta$. To first order in $\Delta \Theta$, first we have $f_1-f_2\simeq \Delta\Theta~\partial_{\bar{\Theta}} f_{\bar{\Theta}}$, while expanding Eq.~(\ref{eq:twopoint_psi}) before Fourier transformation gives $n_1-n_2 \simeq (c^2-s^2)\Delta\Theta ~ \partial_{\bar{\Theta}} f_{\bar{\Theta}}$. Both occupation differences thus involve the same integral up to the leading order in $\Delta \Theta$,
\begin{align}
\int_{-\infty}^{\infty}d\varepsilon ~ \left( \partial_{\bar{\Theta}} f_{\bar{\Theta}} \right)^2 &= \frac{k_B}{\bar{\Theta}} \frac{\pi^2-6}{18}.
\end{align}
Since $(c^2-s^2)^2=\alpha\beta$, relative to the equilibrium noise at $\bar{\Theta}$, the change in the reference noise becomes,
\begin{align}
\Delta S_{\rm ref}
&=\frac{k_BG_0\mathcal R}{\bar\Theta}
\frac{\pi^2-6}{9}(1-\alpha\beta\mathcal R)
(\Delta\Theta)^2+\dots ,
\end{align}
as stated in the main text in Eq.~(\ref{eq:refnoise_expansion}). Here, we represent $\Delta S_{\rm ref} = S_{\rm ref} - 4 k_B \bar{\Theta} G_0 \mathcal{R}$. 

\twocolumngrid

\bibliography{references}

\end{document}